\documentclass[fleqn,usenatbib]{mnras}

\usepackage{newtxtext,newtxmath}

\usepackage[T1]{fontenc}

\DeclareRobustCommand{\VAN}[3]{#2}
\let\VANthebibliography\thebibliography
\def\thebibliography{\DeclareRobustCommand{\VAN}[3]{##3}\VANthebibliography}

\usepackage{graphicx}	
\usepackage{amsmath}	

\usepackage{amssymb}	

\newcommand{\be}{\begin{equation}}
\newcommand{\ee}{\end{equation}}

\title[Emulating Line Emission]{Gaussian Process Emulator for Extragalactic Submillimeter Line Emission}

\author[P. C. Breysse et al.]{
Patrick C. Breysse,$^{1,2}$\thanks{E-mail: pbreysse@smu.edu (PCB)}
Anthony R. Pullen,$^{2}$
Rachel S. Somerville,$^3$
and Cecilia Tipping$^1$
\\
$^{1}$Department of Physics, Southern Methodist University, Dallas, TX 75275, USA\\
$^{2}$Center for Cosmology and Particle Physics, Department of Physics, New York University, 726 Broadway, New York, NY 10003, USA\\
$^3$Center for Computational Astrophysics, Flatiron institute, New York, NY 10010, U.S.A.\\
}

\date{Accepted XXX. Received YYY; in original form ZZZ}

\pubyear{2026}

\begin{document}
\label{firstpage}
\pagerange{\pageref{firstpage}--\pageref{lastpage}}
\maketitle

\begin{abstract}
Line emission from gas in the interstellar medium of galaxies can be used as a luminous tracer of large scale structure, and will be heavily utilized in the upcoming generation of large astronomical surveys and Line Intensity Mapping experiments. However, interpreting these results requires modeling both the physical processes that shape galaxy formation, as well as how gas properties impact the observable line emission, a task made challenging by the computational costs of realistic physics-based modeling approaches. We present an emulator that produces fast, accurate predictions of submillimeter line emission based on the relevant physical properties of the line emitting gas. We use Gaussian processes to emulate a state-of-the-art semianalytic model which predicts the luminosities of rotational transitions of CO molecules as well as that of the \ion{C}{ii} fine structure line as a function of a galaxy's star formation rate, metallicity, gas content, physical size, and stellar mass. The resulting emulator is lightweight enough to run on a laptop, roughly 1000 times faster per galaxy than the original model, and retains percent-level accuracy on log luminosities. We perform several tests to demonstrate the robustness and utility of the emulator, including computation of line luminosity functions and their moments, values which are critical for line intensity mapping measurements, and find the accuracy of the emulator to be sufficient for application to many current and near-future experimental results, with percent-level errors on the luminosities of individual galaxies, and sub-10\% errors on the moments of line luminosity functions.
\end{abstract}




\section{Introduction}
The multi-scale nature of galaxy formation and evolution presents a significant challenge for modern extragalactic astrophysics. The large-scale gross properties of galaxies (morphology, color, luminosity, etc.) are known to emerge from physical processes like star formation, supernovae, and AGN feedback which take place on orders-of-magnitude smaller scales \citep{Somerville2015a}. This means that modeling or simulating these processes over a full galaxy requires some combination of heavy approximation and significant computational resources. Efforts to model galaxies range from expensive numerical hydrodynamical simulations \citep{Vogelsberger2014,Schaye2015,Pillepich2018,Dave2019,Hopkins2018} which directly solve the partial differential equations of fluid and thermal dynamics in a spatially resolved manner, to simple scaling-relation models \citep{Li2016,Padmanabhan2019} which are extremely quick to evaluate but which carry little insight into the underlying physics. Even numerical hydrodynamical simulations rarely resolve the internal structure of the interstellar medium (ISM) to the extent that would be required to make accurate predictions of emission from ionized H$_{\rm II}$ regions, photo-dissociation regions (PDR) or dense molecular gas clouds.  

This modeling challenge is exacerbated further by the massive data volume enabled by modern instrumentation. Interpreting a state-of-the-art galaxy survey often requires modeling thousands or millions of galaxies simultaneously, a task that is completely intractable for the most detailed, expensive numerical simulations.  This challenge is perhaps most strongly highlighted by the advent of line intensity mapping (LIM) surveys \citep{Kovetz2017,Chang2027}.  LIM experiments seek to measure not individual galaxies, but the aggregate, unresolved line emission of every galaxy in a targeted volume.  This means that they at least in principle lack a magnitude limit, requiring us to model even the faint but numerous galaxies which make up the faint end of the luminosity function, over a huge volume.

LIM surveys, as their name suggests, target line emission.  Initial efforts focused on the 21 cm spin-flip line from neutral hydrogen \citep{Liu2020,Chang2010,HERA2023,CHIME2026,Paul2026} but more recent projects have arisen targeting a wide range of other lines.  We will focus here on rest-frame millimeter and submillimeter emission lines, specifically the 158 $\mu$m fine-structure transition of \ion{C}{ii} ions and the lowest few rotational transitions of CO molecules, with rest frequencies in multiples of 115 GHz.  These lines are valuable probes of the high-redshift interstellar medium, particularly the densest phases which make up the fuel for star formation. CO and \ion{C}{ii} are also quite popular as LIM targets.  Early measurements of CO have been published by the CO Mapping Array Project \citep[COMAP,][]{s2_I,s2_II,s2_III}, the CO Power Spectrum Survey \citep[COPSS,][]{Keating2016}, and the Millimeter-wave Intensity Mapping Experiment \citep[mmIME,][]{Keating2020}. Cross-correlation measurements have been made by \citep{Yang2019} and \citep{Chiang2026}. Many more efforts are on the horizon \cite{Ade2020,Karkare2022,CCAT2023,Pullen2023}.  Besides these LIM projects, we also expect to see a massive uptick in submm line observations from projects like the next-generation Very Large Array \citep[ngVLA][]{Murphy2018} and the Atacama Large-Aperture Submm/mm Telescope \citep[AtLAST][]{Mroczkowski2025}.

Maximizing the returns from these new line data will require a shift in how we model and interpret them.  Of our current tools, those which are fast enough to model huge data volumes do not capture the small-scale physics, while those which accurately realize the small scales are too slow to simulate huge numbers of sources. However, there has been recent progress towards finding a middle ground. The problem can be broken down into two parts: modeling the relevant 'intrinsic' physical properties of galaxies (such as gas density, ionization/excitation state, temperature, and chemical composition), and modeling the emergent line emission of interest based on these gas properties. For the first part, semi-analytic models (SAMs) use simplified scaling laws within cosmological halo formation histories (`merger trees') to describe physical processes such as cooling and heating, gas accretion, star formation and chemical enrichment, stellar feedback, and black hole formation, accretion, and feedback. They can predict global galaxy properties, but not the detailed internal structure. For the second part, sub-grid models for the ISM can be applied in post-processing on top of either SAMs or low-resolution hydro sims, and then coupled with a spectral synthesis code such as \texttt{CLOUDY} \citep{Ferland2017} or a photo-dissociation code such as \texttt{DESPOTIC} \citep{2014MNRAS.437.1662K}. Examples of applying this approach to SAMs include \citet{Lagos2012,Popping2016,Popping2019,Yang2021}, and examples of sub-grid line emission models applied to hydro sims include \citet{Narayanan2014,Olsen2017,Olsen2021,Hirschmann2023,Garcia2024}.

In this work, we will explore the use of \textit{emulation} of the line emission modeling component to increase the speed of this part of the computation.  Specifically, we seek to emulate the submillimeter line emission model created by \citet[][P19]{Popping2019}, which has been shown to reproduce a wide range of existing CO and \ion{C}{ii} observations.  We will hereafter refer to the P19 model as the ``submm SAM".  The goal of our emulator is to reproduce the output of the submm SAM, i.e. the predicted line luminosities, but in significantly less computational time.  The goal is to create a fast, flexible tool which can be used to make predictions for both LIM and conventional galaxy observations. The line emission emulator can be applied on top of any galaxy model that can provide the necessary input quantities, which could be a SAM, a semi-empirical model, or a numerical hydrodynamical simulation. 

The P19 submm SAM presents an ideal target for emulation.  It takes as input exactly six known parameters: an individual galaxy's stellar and cold masses, its physical size, its metallicity, its current rate of star formation, and its redshift. This makes it trivially obvious which features to select as input for the emulator.  Second, the line luminosity is a fairly smooth function of these parameters, which should be straightforward to interpolate.  This means that, at least within the range of parameter values of a given training set, we can expect to see very few large outliers which would damage the reliability of a regression.  Finally, the relative speed of the submm SAM compared to other simulation methods means that we can easily generate both training and validation data, allowing us to flexibly test different training configurations and maximize confidence in our results.

Since we expect the line luminosities to be fairly simple and well-behaved, we select a simple Gaussian Process Regression (GPR) as our emulation method.  GPR provides a fast, flexible tool to interpolate between known data points which, as in the case of the submm SAM, are produced from some unknown, high-dimensional function. Its broad utility means that there are numerous well-tested public tools that we can readily adapt to our problem. These factors have led to the use of GPR to solve a wide range of problems across the field of astrophysics \citep{Aigrain2023}, with applications ranging from astroseismology \citep{Bowman2022} to pulsar timing \citep{Larsen2024} to active galactic nuclei \citep{Zhang2023psr} to the epoch of reionization \citep{Acharya2024}.  The principal disadvantage of GPR is its poor scaling with the number of training points, a challenge which we will solve by splitting our regression up into several parts.

The organization of the remainder of this paper is as follows.  Section 2 provides a brief review of the semianalytic model we seek to emulate.  Section 3 describes our Gaussian Process emulator, our goals for its speed and accuracy, and how it is trained. We evaluate the emulator against these goals in Section 4.  Section 5 discusses the successes and limitations of the emulator, and sketches some possible future use cases.  We conclude in Section 6.


\section{Semi-analytic sub-mm Line Emission Model}
The simulation pipeline we seek to emulate here (the ``submm SAM") was originally developed as a postprocessing tool to predict line emission from galaxies simulated using the Santa Cruz Semi-analytic Model (hereafter referred to as ``SC SAM"). Our goal here is to emulate the submm SAM, but the underlying SC SAM will form the basis for our validation data. In this section we briefly summarize the methodology behind the SAM and submm SAM.  Most of the details of the workflow for predicting line emission are described in more detail in \citet{Yang2021}.

\subsection{The Santa Cruz Semi-analytic model for galaxy formation}
The process begins with a set of dark matter halos, which can either be selected from an N-body simulation \citep[e.g.][]{2016MNRAS.457.4340K} or drawn from a user-specified grid of masses and redshifts.  The merger history of each halo is either directly extracted from the N-body simulation or simulated based on an extended Press-Schechter (EPS) formalism \citep{1999MNRAS.305....1S}. The SC SAM galaxies used in this work for training and validation are generated using the latter method. The SC SAM then applies a set of physically motivated treatments to model mergers, gas heating and cooling, ISM partitioning, photo-ionization, and feedback processes \citep{1999MNRAS.310.1087S,2008MNRAS.391..481S,2012MNRAS.423.1992S,2014MNRAS.444..942P,2014MNRAS.442.2398P,Somerville2015,Somerville:2021}.  The results have been shown to accurately reproduce a wide range of galaxy observations \citep{2012MNRAS.423.1992S,Somerville2015,2019MNRAS.483.2983Y,2019MNRAS.490.2855Y,Somerville:2021}.  However, many uncertainties and tensions still exist within the SAM, \citep[see e.g.][]{2019ApJ...882..137P,Somerville:2021}. For this reason, we do not rely solely on the SC SAM to generate training and validation sets. 

The specific parameters we use for the SC SAM are identical to those used in \citet{Yang2021}.

\subsection{The P19 sub-grid model for sub-mm line emission}
The P19 submm SAM works by dividing each simulated galaxy into annuli, and partitioning the ISM in each annulus based on its predicted gas surface density, metallicity, and star formation rate.  The simulation then assumes a mass function for molecular clouds within each annulus, and an internal density profile within each cloud, and randomly draws a sample of molecular clouds to match the predicted molecular ISM content.  These clouds are binned into zones within each annulus, and each zone is then compared to a linearly-interpolated lookup table where line luminosities have been predicted by the spectral synthesis code \textsc{DESPOTIC} \citep{2014MNRAS.437.1662K}.  The results from each zone are summed together to predict the total galaxy line luminosity. The submm SAM has been optimized to reproduce as much as possible the ability of more expensive simulations to self-consistently predict emission from multiple lines using a single physically-motivated model, while remaining fast enough to simulate large cosmological volumes.  However, it is still quite computationally expensive to simulate the millions of galaxies necessary to model, for example, a LIM survey, which motivates our emulation task here.

Note that we restrict out simulation here to central galaxies, as we expect those to dominate the line emission at the redshifs we consider here \citep{Yang2022}.

\section{Gaussian Process Emulator}
\label{sec:emulator}
The submm-SAM, at a basic level, computes a function $L(\vec{p},z)$, where $L$ is the luminosity of a submillimeter emission line observed at redshift $z$ and the parameters $\vec{p}=(M_\star,{\rm SFR}, M_{\rm gas}, Z, R_d,z)$ are the physical galaxy properties assumed to control line emission.  $M_\star$ is the stellar mass of a galaxy, SFR is its instantaneous star formation rate, $M_{\rm gas}$ is the mass of cold gas it contains, $Z$ is the metallicity of the cold gas phase, $R_d$ is the disk scale radius, and $z$ is the galaxy redshift.  From here we will follow \citet[][hereafter Z23]{Zhang2023} and refer to $L(\vec{p},z)$ as the line luminosity relation, or LLR.  We lack an explicit functional form for the LLR of any of our lines, so we will compute the LLR at specific values of $\vec{p}$ and use GPR to interpolate between them.  Because both galaxy luminosities and the parameters $\vec{p}$ have values spanning several orders of magnitude, we will actually perform the interpolation for $\log(L)$ as a function of $\log(\vec{p})$, to avoid numerical issues.

A GPR is a probabilistic model that estimates a function based on covariances between its value at different points \citep{Aigrain2023}.  Formally, any sample of $N$ log luminosities $\log(\vec{L}_i)=\log(L_1,L_2,...,L_N)$ predicted by the function are assumed to be a sample from a multivariate Gaussian distribution
\be
p(\log(\vec{L})) = \mathcal{N}(\vec{m},\mathbf{K}),
\ee
where $\mathcal{N}$ is the Normal distribution with mean vector $\vec{m}$ and covariance $\mathbf{K}$.  In the general case, the mean and covariance are functions of the parameters $\vec{p}$ and some hyperparameters, i.e.
\be
\vec{m}_i=\vec{m}(\vec{p},\vec{\theta})
\ee
and
\be
\mathbf{K}_{ij}=\mathbf{K}(\vec{p}_i,\vec{p}_j,\vec{\phi}),
\ee
where $\vec{\theta}$ and $\vec{\phi}$ are the hyperparameter vectors.  Many possible forms exist for the mean and kernel functions, with the specific choice depending on the properties of the specific problem in question.

In order to assess the performance of our emulator, we have several quantitative goals:
\begin{enumerate}
\item A significant improvement in evaluation time over the base submm SAM.
\item Lightweight enough to run on a laptop-grade CPU.
\item Accuracy of $\sim1\%$ or better in $\log(L)$ for typical SAM-predicted galaxies.
\item Accuracy of $\sim10\%$ or better for the moments of the SAM-predicted line luminosity function.
\item Accuracy of $\sim10\%$ or better for moments of the line-luminosity function predicted by a non-SAM model.

\end{enumerate}
The reasoning behind the first goal is obvious, there would be little point in emulating the submm SAM if the resulting calculation was not any faster.  For the second goal, the LLR as modeled here is expected to be a smooth function of a relatively small number of parameters, so it should not require massive computational resources to emulate.  By creating a lightweight emulator capable of running on a single machine, we will maximize the utility of the resulting emulator.  Beyond that, the LLR as modeled assumes each galaxy luminosity is computed independently as a function of only internal features. Emulating multiple galaxies at once is therefore trivially parallelizable should even more speed be required.  If use cases arise where CPU parallelization proves insufficient, future versions of our emulator can straightforwardly be designed to take advantage of modern GPU infrastructure.

For our accuracy goals, galaxies in reality do not have arbitrary values of $\vec{p}$. For example, we do not expect to see galaxies with very high star formation rates and very low gas content.  The Santa Cruz SAM and other galaxy property simulations output galaxies which are restricted to a certain subvolume of the broader $\vec{p}$ space.  Z23 quantified this subvolume in terms of the Conditional Galaxy Property Distribution (CGPD) $\Phi(\vec{p}|M,z)$, the probability $\Phi$ of observing a galaxy with properties between $\vec{p}$ and $\vec{p}+d\vec{p}$ in a dark matter halo of mass $M$ at redshift $z$.  

For goal (iii), we seek to maximize the performance of the emulator for galaxies similar to those output by the Santa Cruz SAM, as that provides a reasonable guess at the space of $\vec{p}$ values occupied by real galaxies. However, we of course do not know for certain if the CGPD predicted by the SAM, or any other simulation, perfectly reflects reality.  Therefore we will train over a somewhat broader range of $\vec{p}$ to allow the emulator to predict galaxy luminosities outside of the space spanned by the SAM (see Section \ref{sec:training} for more detail).  

Finally, one of the principal motivators for building this emulator is to model the large galaxy populations necessary to study line intensity mapping data.  LIM surveys create three-dimensional maps of the unresolved line intensity $T(\mathbf{x})$ (here expressed as a brightness temperature).  These maps are typically analyzed in terms of their power spectra,
\be
P(k)=\frac{1}{V_{\rm surv}}\left<\left|\widetilde{T}(\mathbf{k})\right|^2\right>
\ee
where $\widetilde{T}(\mathbf{k})$ is the Fourier transform of $T(\mathbf{x})$ and $V_{\rm surv}$ is the comoving volume covered by a survey.  The expected power spectrum of a CO or \ion{C}{ii} survey takes the form
\be
P(k)=\left<T\right>^2b^2P_m(k)+P_{\rm shot},
\ee
where $\left<T\right>$ is the sky-averaged mean line intensity, $b$ is the luminosity-weighted galaxy bias, $P_m$ is the power spectrum of the underlying dark matter, and $P_{\rm shot}$ is a scale-independent shot noise component due to the discreteness of the emitting sources.  Full details of the LIM power spectrum can be found in, e.g. \citet{Bernal2022}, but for our purposes here the important facts are how $P(k)$ depends on the galaxy line luminosities.  Specifically, the line luminosity enters through
\be
\left<T\right>\propto\int_0^\infty L\frac{dn}{dL}dL
\ee
and
\be
P_{\rm shot}\propto \int_0^\infty L^2\frac{dn}{dL} dL,
\ee
where $dn/dL$ is the luminosity function of the target line. Because the bias $b$ is luminosity weighted, it is also weakly dependent on the luminosity function. 

In addition to the autocorrelation, we are also frequently interested in cross-correlations of pairs of lines, both as a means of removing observational systematics and as a means of probing the relationship between the two lines and their emitters. We thus include in goal (iv) the cross-power spectrum between a pair of intensity maps, which is given by
\be
P_\times(k)=\left<T_1\right>b_1\left<T_2\right>b_2P_m(k)+P_{\times,{\rm shot}}.
\label{xpow}
\ee
Assuming linear evolution, the clustering parts now depends on the average intensities $\left<T_1\right>$ and $\left<T_2\right>$ and biases $b_1$ and $b_2$ of each line. The shot power takes a different form, and can be expressed as 
\be
P_{\times,{\rm shot}}\propto\int L_1L_2\frac{dn}{dL_1dL_2}dL_1dL_2.
\label{xshot}
\ee
The cross-shot thus encodes important information about how the two lines trace the same population of halos.

Therefore, our final set of accuracy goals is to ensure that the emulator predicts the same values for the first two moments of $dn/dL$ as the submm SAM, as well as the cross-shot amplitude.  In doing so, we will ensure that the emulator will predict LIM power spectra to sufficient accuracy.  We choose 10\% as the threshold here, as this is solidly below the near-future experimental errors for current-generation LIM experiments \citep[see, e.g.][]{s2_III}.  We will perform this moments test on two different classes of luminosity function: one using galaxies with properties predicted by the Santa Cruz SAM, and another for galaxies predicted by the Illustris TNG simulation \citep{Springel2018,Pillepich2018,Marinacci2018,Nelson2018,Naiman2018}.  The second test will ensure that, though the Santa Cruz and submm SAM's form the primary basis for this work, the emulator will retain robustness to non-SAM models.

\subsection{Emulator setup}

We use the \texttt{gpytorch} python package \citep{gpytorch} as the basis for our emulator, training a separate emulator for each emission line and redshift bin.  Within each redshift bin, the emulator takes as input the five non-redshift galaxy parameters, with the redshift dependence captured by the binning (see Section~\ref{sec:training}).  Prior to training, we rescale each input parameter linearly onto the unit interval using the range of the training set, and we standardize $\log(L)$ to zero mean and unit variance.  All quantities below refer to these normalized units, and emulator outputs are transformed back to $\log(L)$ after evaluation.  We find that fairly simple choices of the mean and kernel functions are sufficient for our goals.  Specifically, we assume a quadratic mean
\be
m(\vec{p},\vec{\theta}) = \theta_0+\sum_{k}\theta_k p_k+\sum_{k\le l}\theta_{kl}\,p_kp_l,
\ee
where the hyperparameters $\vec{\theta}=(\theta_0,\theta_k,\theta_{kl})$ capture the overall mean of $\log(L)$ and its large-scale trends and curvature with respect to each of the parameters in $\vec{p}$, including the cross terms between them.  For the kernel, we choose a sum of two radial basis function (RBF) components
\begin{multline}
\mathbf{K}_{\rm RBF}(\vec{p}_i,\vec{p}_j,\vec{A},\vec{\ell})\\
=\sum_{a=1}^{2}A_a\exp\left[-\frac{1}{2}(\vec{p}_i-\vec{p}_j){\rm diag}\left(1/\vec{\ell}_a^{\,2}\right)(\vec{p}_i-\vec{p}_j)^\top\right],
\end{multline}
where $A_a$ sets the amplitude of each component and $\vec\ell_a$ is a vector of hyperparameters denoting an independent smoothing scale in each dimension of $\vec{p}$.  We find that a single RBF component, whose smoothing scales are set mostly by the regions of parameter space where $\log(L)$ varies slowly, produces a systematic bias near the center of the parameter space.  The second component allows the emulator to resolve this localized structure.  We also include a diagonal noise term 
\be
\mathbf{K}_N(\vec{p}_i,\vec{p}_j,\sigma)=\sigma^2\mathbf{I}_{ij},
\ee
where $\sigma$ sets the noise scale and $\mathbf{I}$ is the identity matrix.  Since the submm SAM does not have any uncertainty on its calculations, we fix $\sigma^2=10^{-6}$ rather than treating it as a free hyperparameter.  This value is small compared to the variance of the training data, but large enough to keep the covariance matrix numerically stable.  The full kernel is thus
\be
\mathbf{K}(\vec{p}_i,\vec{p}_j,\vec{\phi})=\mathbf{K}_{\rm RBF}(\vec{p}_i,\vec{p}_j,\vec{A},\vec{\ell})+\mathbf{K}_N(\vec{p}_i,\vec{p}_j,\sigma),
\ee
with kernel hyperparameters $\vec{\phi}=\left(\vec{A},\vec{\ell}_1,\vec{\ell}_2\right)$, which we fit jointly with the mean hyperparameters $\vec{\theta}$.

We train the emulator by maximizing the leave-one-out (LOO) pseudo-likelihood of the training data \citep{Rasumssen2006}.  For each training point $i$, the GP prediction conditioned on the remaining $N-1$ points is Gaussian with mean and variance
\be
\mu_{-i}=y_i-\frac{\left[\mathbf{K}^{-1}(\vec{y}-\vec{m})\right]_i}{\left[\mathbf{K}^{-1}\right]_{ii}},\qquad
\sigma_{-i}^2=\frac{1}{\left[\mathbf{K}^{-1}\right]_{ii}},
\ee
where $\vec{y}$ is the vector of training values of $\log(L)$.  The LOO pseudo-likelihood is then
\be
\ln\mathcal{L}_{\rm LOO}(\vec{\theta},\vec{\phi})=\sum_{i=1}^{N}\left[-\frac{1}{2}\ln\sigma_{-i}^2-\frac{(y_i-\mu_{-i})^2}{2\sigma_{-i}^2}-\frac{1}{2}\ln2\pi\right].
\ee
Unlike the more commonly used marginal likelihood, this quantity directly measures the ability of the emulator to predict points outside of its training set.  We maximize $\ln\mathcal{L}_{\rm LOO}$ using the L-BFGS algorithm with a strong-Wolfe line search, which we find converges far more quickly and reliably than first-order optimizers such as Adam.  All calculations are performed in double precision using exact Cholesky decompositions of $\mathbf{K}$, as the conjugate-gradient solver used by default in \texttt{gpytorch} fails to converge for our nearly singular covariance matrices.  Because the likelihood surface can have multiple local maxima, we repeat the optimization from several randomly chosen initial smoothing scales and keep the result with the highest $\ln\mathcal{L}_{\rm LOO}$.


The submm SAM code as designed takes the parameters $(M_\star,{\rm SFR}, M_{\rm gas}, Z, R_d, z)$ as inputs, which are then used to interpolate over a set of \texttt{DESPOTIC} simulation outputs.  However, the input parameters are transformed somewhat before being combined with \texttt{DESPOTIC}. As described in \citet{Popping2019} and \citet{Somerville2015}, the submm SAM first computes the mean gas surface density
\be
\Sigma_0=\frac{M_{\rm gas}}{4\pi R_d^2},
\ee
the mean stellar surface density
\be
\Sigma_{0,\star}=\frac{M_{\star}}{2\pi (R_d/1.7)^2},
\ee
and the threshold stellar surface density where the star formation rate falls to zero
\be
\widetilde{\Sigma}_\star= 20\ M_{\sun}\ {\rm pc}^{-2}\frac{\Lambda^{4/7}}{D_{\rm MW}}\frac{1}{\sqrt{1+U_{\rm MW}D_{\rm MW}^2}}.
\ee
The final expression comes from \citet{Gnedin2011}, and uses
\be
\begin{split}
\Lambda&\equiv\ln(1+gD^{3/7}_{\rm MW}(U_{\rm MW}/15)^{4/7}),\\
g&\equiv\frac{1+\alpha s+s^2}{1+s},\\
s&\equiv\frac{0.04}{D_*+D_{\rm MW}},\\
\alpha&\equiv5\frac{U_{\rm MW}/2}{1+(U_{\rm MW}/2)^2},\\
D_*&\equiv1.5\times10^{-3}\ln(1+(3U_{\rm MW})^{1.7}),
\end{split}
\ee
where $D_{\rm MW}\equiv Z/Z_{\sun}$ is the dust-to-gas ratio, here assumed to be proportional to metallicity, and $U_{\rm MW}={\rm SFR}/(1\ M_{\sun}\ {\rm yr}^{-1})$ is the ultraviolet background, here assumed to be proportional to the star formation rate.

In order to most efficiently match the parameters actually used by the submm SAM, then, we do not pass the original $\vec{p}=(M_\star,{\rm SFR}, M_{\rm gas}, Z, R_d)$ to our emulator.  Instead, we train on a modified space $\vec{p}'\equiv(\Sigma_0,\Sigma_{0,\star},\widetilde{\Sigma}_*,Z,R_d)$, which carries identical information but more fairly spans the submm SAM calculation.  The final emulator code still takes inputs in the form of $\vec{p}$, but they are first transformed into $\vec{p}'$ before being passed to the \texttt{gpytorch} code.


\begin{figure}
\centering
\includegraphics[width=\columnwidth]{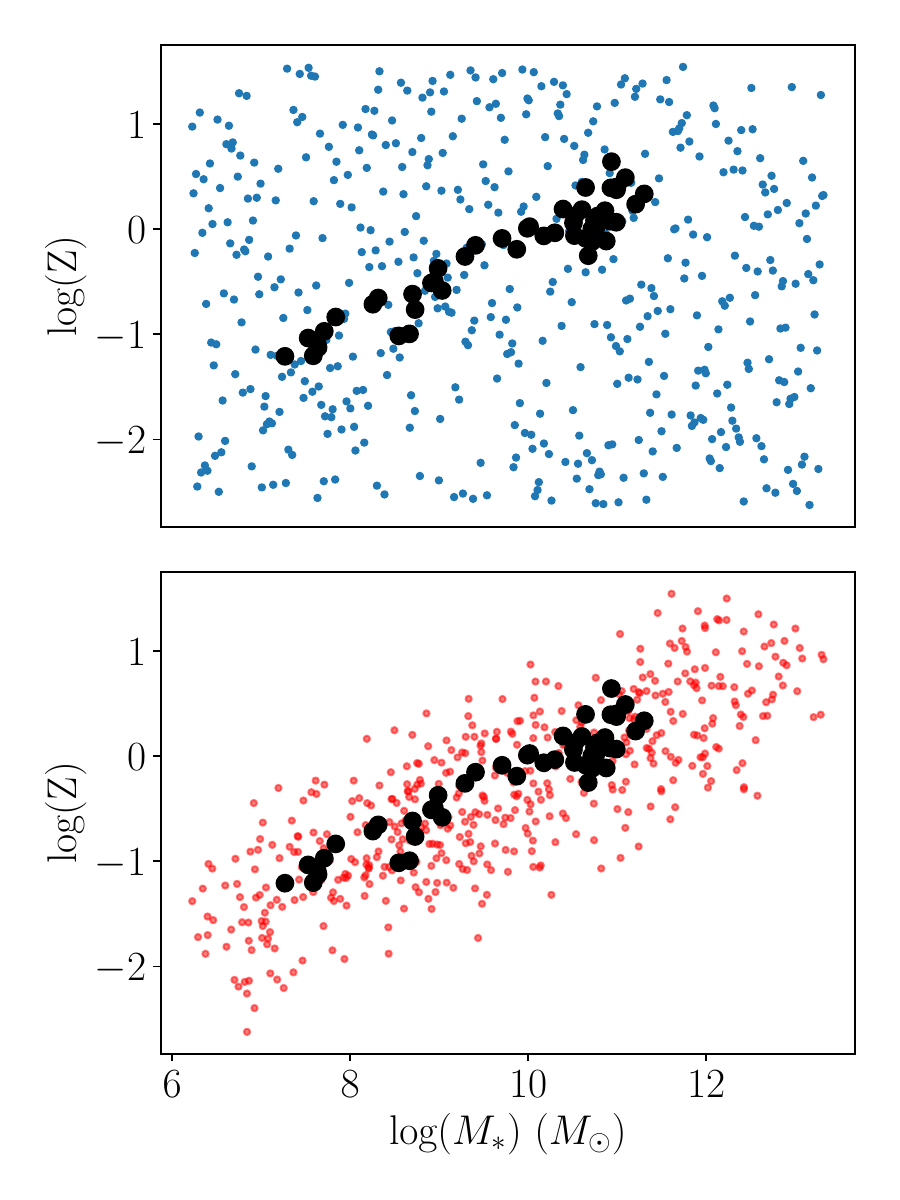}
\caption{Schematic comparison of a basic latin hypercube method for generating training data (top) to our PCA-based method (bottom).  Black points show metallicities and stellar masses for a sample of SAM-generated galaxies.  Blue points show a set of training points generated by latin hypercube sampling, red show the same generated by sampling the principal components of the SAM data.}
\label{fig:pca_demo}
\end{figure}

\subsection{Training Data}
\label{sec:training}

A known disadvantage of GPRs is their poor scaling with the number of training points $N$. Training requires repeated factorization of the $N\times N$ covariance matrix, at a cost of $\mathcal{O}(N^3)$ in time and $\mathcal{O}(N^2)$ in memory. Once trained, the factorization can be cached, and the predictive mean for each new galaxy requires only $\mathcal{O}(N)$ operations, or $\mathcal{O}(N^2)$ if the predictive variance is also required. If we wish to meet our goal of a significant speedup on laptop-scale systems we therefore need to select our training data carefully. First, we train separate smaller emulators for galaxies at different redshifts. The redshift evolution of the submm SAM output is weak, but nonzero, so if we split our training data into $N_{\rm bin}$ redshift bins each containing $N_i$ samples, the training cost falls from $\mathcal{O}((N_iN_{\rm bin})^3)$ to $\mathcal{O}(N_i^3N_{\rm bin})$, and the cost of evaluating each galaxy falls from $\mathcal{O}(N_iN_{\rm bin})$ to $\mathcal{O}(N_i)$.

Second, we restrict the volume of $\vec{p}$ space we train on to center on the galaxies predicted by the SAM to actually exist.  Consider two extreme options, displayed in the top panel of Figure \ref{fig:pca_demo}.  On the one hand, we could simply use the galaxies output by the SAM to train.  That would maximize our efficiency for a SAM-like galaxy population, but would leave us blind to galaxies outside of that relatively narrow corner of $\vec{p}$ space.  On the other hand, we could simply evenly sample $\vec{p}$ space using a latin hypercube or other similar technique.  This would let us study a wider range of galaxies, but means we would spend a large amount of our training time on extreme systems which are unlikely to exist in reality (in the case of this example, systems with high metallicity and low SFR and vice versa).

Instead, we choose a compromise option which is sketched in the lower panel of Figure \ref{fig:pca_demo}. We run a gridded sample of SAM galaxies, drawing 1000 dark matter halos in each of 100 halo mass bins between $10^9$ and $10^{14}$ $M_{\sun}$.  Then, we run the central galaxy in each halo through the submm SAM to compute its line luminosities.  We repeat this process at 8 redshifts evenly spaced between $z=1$ and $8$.  Some fraction of these galaxies will be quenched, which we account for by removing all galaxies with a specific star formation rate (the ratio between SFR and halo mass) below $1/3t_H(z)$, where $t_H(z)$ is the Hubble time. Quenched galaxies should make a negligible contribution to the total cosmic CO and \ion{C}{ii} budget, so assigning zero luminosity to galaxies below some threshold simplifies the model space without changing the total emission statistics. A similar cut was applied in \citet{Yang2021}. The result is a list of values $\vec{p}_{\rm SAM}$ which sample the volume of parameter space the SAM thinks is likely to be occupied.  Then, we take the non-redshift components of $\vec{p}$ and carry out a Principal Component Analysis (PCA).  Doing so transforms $\vec{p}_{\rm SAM}$, in which the different parameters are highly correlated, into a new space $\vec{q}_{\rm SAM}$ in which they are approximately orthogonal.

We can then select our training data $\vec{q}_{\rm train}$ by performing a latin hypercube draw in PCA space. We somewhat arbitrarily select the upper and lower bounds on each $\vec{q}$ axis to be slightly beyond the range sampled by $\vec{q}_{\rm SAM}$.  We can then invert the PCA to return to our original coordinates.  Since we keep all five principal components (i.e. we do not do any dimensionality reduction), the resulting inverse transform is exact.  The result of this procedure is a training sample $\vec{p}_{\rm train}$ which covers a larger volume of $\vec{p}$-space than $\vec{p}_{\rm SAM}$, but retains some of the essential correlation structure, as seen schematically in the lower panel of Figure \ref{fig:pca_demo}.  In this example, we preserve the known physical correlation between stellar mass and metallicity, but we allow for the possibility that the exact relation output by the SAM may not fully match reality.  Our final emulator selects 900 training points for each redshift bin using this method.

\begin{figure*}
\centering
\includegraphics[width=0.8\textwidth]{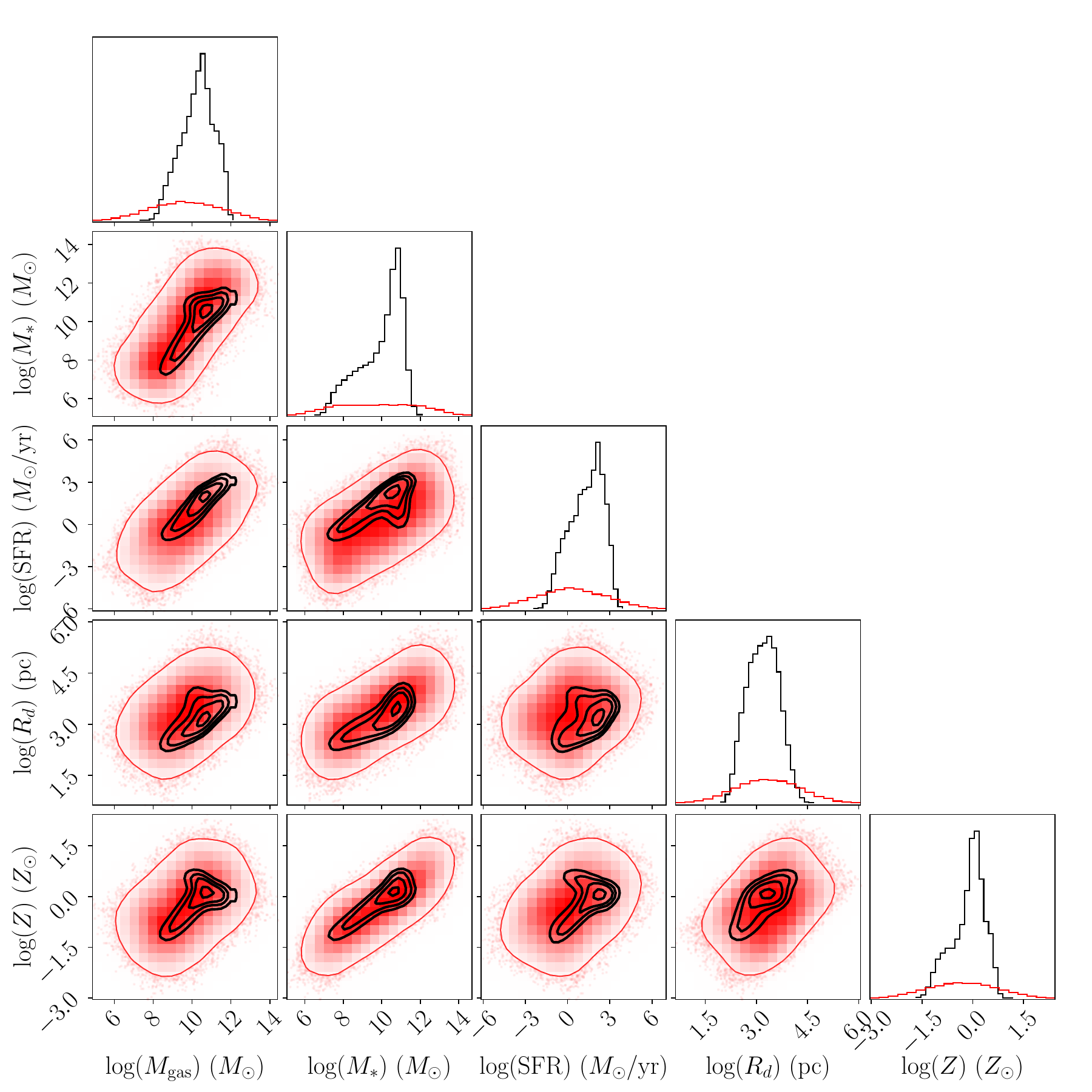}
\caption{Histograms of the gridded Santa Cruz SAM galaxies (black contours) and emulator training data (red contours) for each of the five galaxy parameters.}
\label{fig:trainhist}
\end{figure*}

Figure \ref{fig:trainhist} shows the full range of training data, compared to the volume of parameter space occupied by a SAM grid mode run. Note that only the five parameters plotted in Fig. \ref{fig:trainhist} are generated in this manner. The final parameter, redshift, is drawn as a latin hypercube separately from the PCA procedure.  This is because we expect to see galaxies populating all redshifts more-or-less uniformly in the range we cover.


\section{Results}

We find that, even restricting ourselves purely to CPUs for training and evaluation, the emulator attains a $\sim1000\times$ speedup over the sub-mm SAM on the same hardware.  We tested the speed of the computation on both an M3 Macbook Pro CPU and a single CPU of NYU's Greene computing cluster.  Evaluation times for all five lines are on the order of 10 $\mu$s per galaxy even on the laptop system, versus $\sim10$ ms for the base submm SAM.  Thus, goal (i) of a significant speedup and goal (2) of laptop-scale usability are clearly both met. These evaluation times were estimated based on samples of ~$10^4-10^6$ validation galaxies. In order to reach this speedup, we precompute and store the product of the inverse training covariance matrix and the training data. This quantity depends only on the training set and the fitted hyperparameters, so it can be saved and reused for every evaluation.

Next, we validate the accuracy of the emulator.  Our first test is performed on the $\vec{p}_{\rm SAM}$ grid-mode SAM sample. Though we used these galaxies to establish the bounds of the PCA-space training data, none of the $\vec{p}_{\rm SAM}$ data points themselves are included in training sample.  Our metric here is simple: for each test point we compute the fractional error
\be
\frac{\log\left(L_{\rm GP}\right)-\log\left(L_{\rm submm-SAM}\right)}{\log\left(L_{\rm submm-SAM}\right)},
\ee
where $L_{\rm submm-SAM}$ is the luminosity predicted by the submm SAM and $L_{\rm GP}$ is the maximum likelihood luminosity predicted by the trained Gaussian Process. To meet goal (iii), this quantity needs to consistently be below $\sim1\%$.  

\begin{figure}
\centering
\includegraphics[width=\columnwidth]{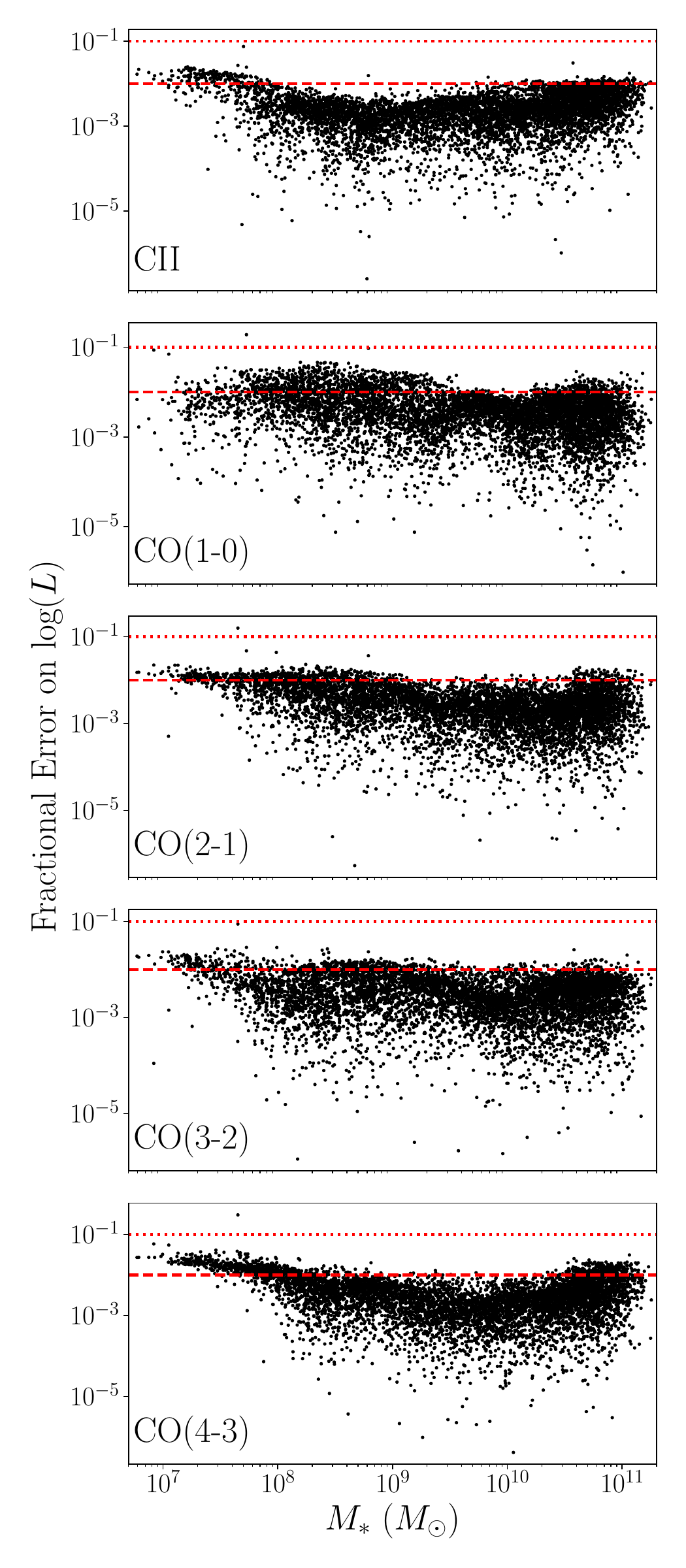}
\caption{Fractional difference in log luminosity between the emulator prediction and the true sub-mm SAM calculation for the grid-mode SAM galaxy population.  Each black dot shows an individual galaxy.  Red dotted lines show $10\%$ error, red dashed lines show $1\%$ error.  Results are shown for $z=2$ galaxies, different redshifts obtain qualitatively similar precision.}
\label{fig:individual_precision}
\end{figure}

Figure \ref{fig:individual_precision} shows the results of this test for SAM galaxies drawn at redshift $2$.  It is clear that the vast majority of tested objects meet our criteria, with 93\% of measured errors falling below 1\% on $\log(L)$.  Of the sample points which fail the test, the overwhelming majority have errors within a few percent, with only three galaxies in the entire sample rising above 10\% error.  We therefore accomplish Goal (iii) of percent-level accuracy for a typical SAM-predicted galaxy.

Moving on to Goal (iv), we can use the SAM points to estimate the true and emulated luminosity function $dn/dL$ of each line at each redshift.  We could compute a rudimentary luminosity distribution by creating a set of luminosity bins $L_i$ and counting how many $\vec{p}_{\rm SAM}$ galaxies produce luminosities within each bin.  However, $\vec{p}_{\rm SAM}$ is computed on an even logarithmically-spaced grid of halo masses, so the abundance of halos at a given mass do not match the cosmological expectation (i.e. $\vec{p}_{\rm SAM}$ contains exactly as many 10$^{10}\ M_{\sun}$ halos as 10$^{14}\ M_{\sun}$, whereas a cosmological sample would have many more of the former).

We can control for this effect by assuming a halo mass function $dn/dM$.  The procedure for computing $dn/dL$ is then to count the number of $\vec{p}_{\rm SAM}$ points in each luminosity bin, weighted by
\be
w \equiv M_h\frac{dn}{dM_h}\Delta\log(M_h),
\ee
where $M_h$ is the halo mass of each galaxy and $\Delta\log(M_h)$ is the bin separation in log halo mass of the original grid sampling. Assuming the SAM halos are evenly spaced in $\log(M_h)$, this procedure will match the cosmological $dn/dL$ in the limit of a large number of test points. 

\begin{figure*}
\centering
\includegraphics[width=\textwidth]{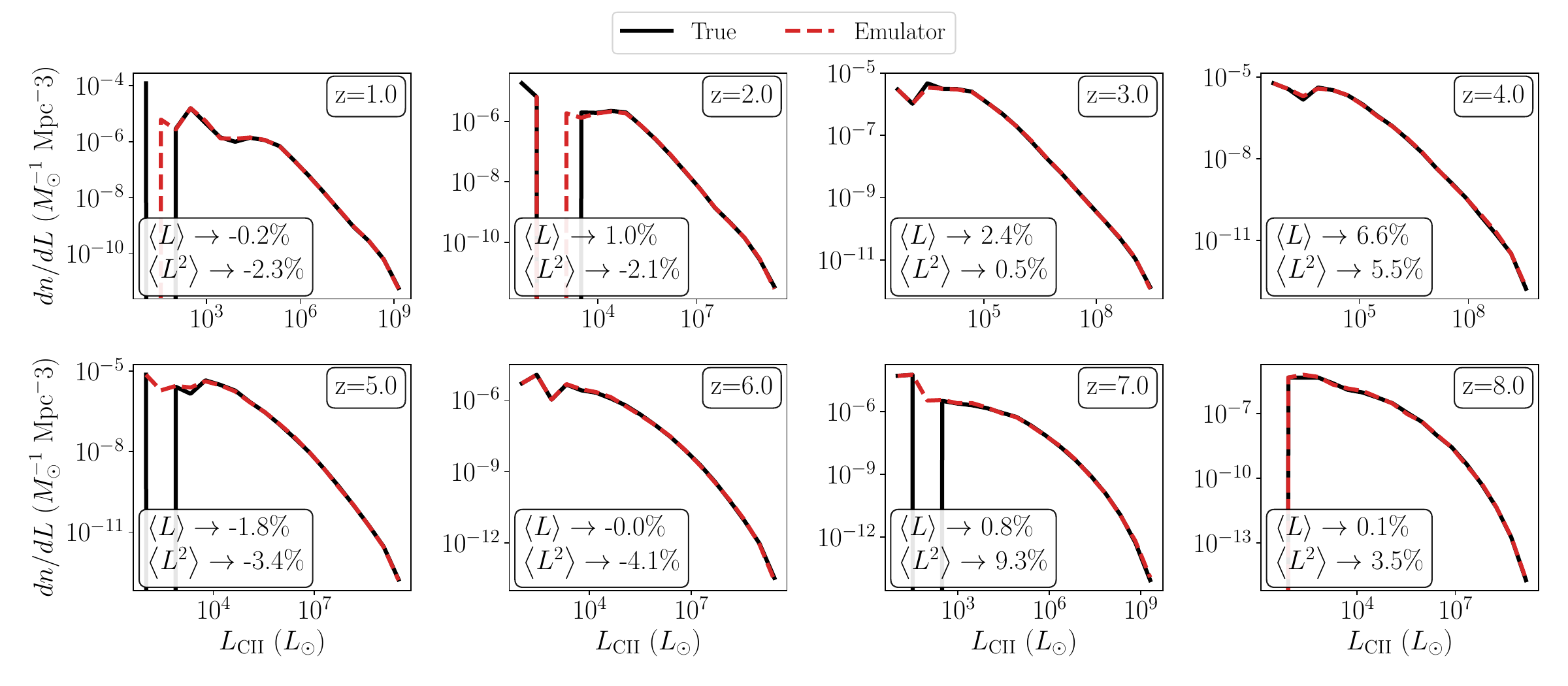}
\caption{\ion{C}{ii} luminosity functions for a SAM galaxy population computed using the ``true" submm-SAM (black solid) and using our emulator (red dashed). Luminosity functions are shown for eight different redshifts, inset boxes give the percent difference between the true and emulated values for the first two moments of the luminosity functions.}
\label{fig:dndL}
\end{figure*}

\begin{figure}
\centering
\includegraphics[width=\columnwidth]{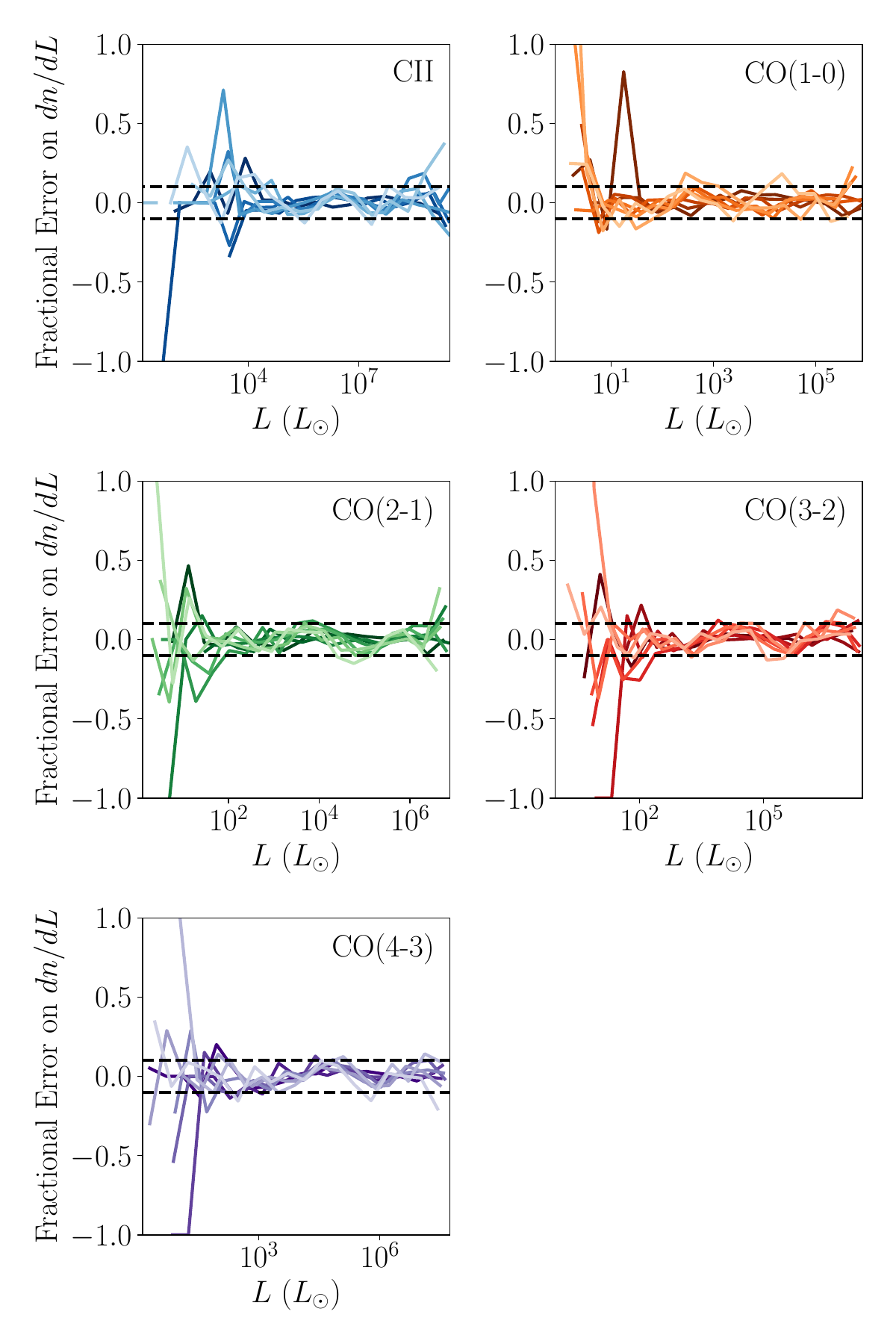}
\caption{Fractional error on the emulated luminosity functions for each of the lines we model. Residuals are plotted for redshifts $z=(1,2,3,4,5,6,7,8)$, going from light to dark shaded lines. Black dashed lines show $\pm10\%$ errors.}
\label{fig:dndL_res}
\end{figure}

As with the tests of individual sources, we can compute $dn/dL$'s using both SAM- and Gaussian Process-computed luminosities.  We can then integrate the resulting functions to predict their moments, which will determine the accuracy of the emulator for LIM purposes.  Figure \ref{fig:dndL} shows a representative sample of these luminosity functions, computed for the \ion{C}{ii} line at redshifts 1 through 8.  Figure \ref{fig:dndL_res} shows the fractional differences between the true and emulated luminosity functions for the five lines we simulate here at the same range of redshifts.  The largest deviations between the true and emulated functions occurs at the lowest $L$ bins. At this point, there are very few simulated galaxies per bin, so even a small error moving a single galaxy from one bin to another can create a large change in the binned estimate. A similar effect happens in the largest $L$ bins. These deviations are not an artifact of the emulator per se, but of the simple binned estimator we use for the luminosity function.

\begin{figure}
\centering
\includegraphics[width=\columnwidth]{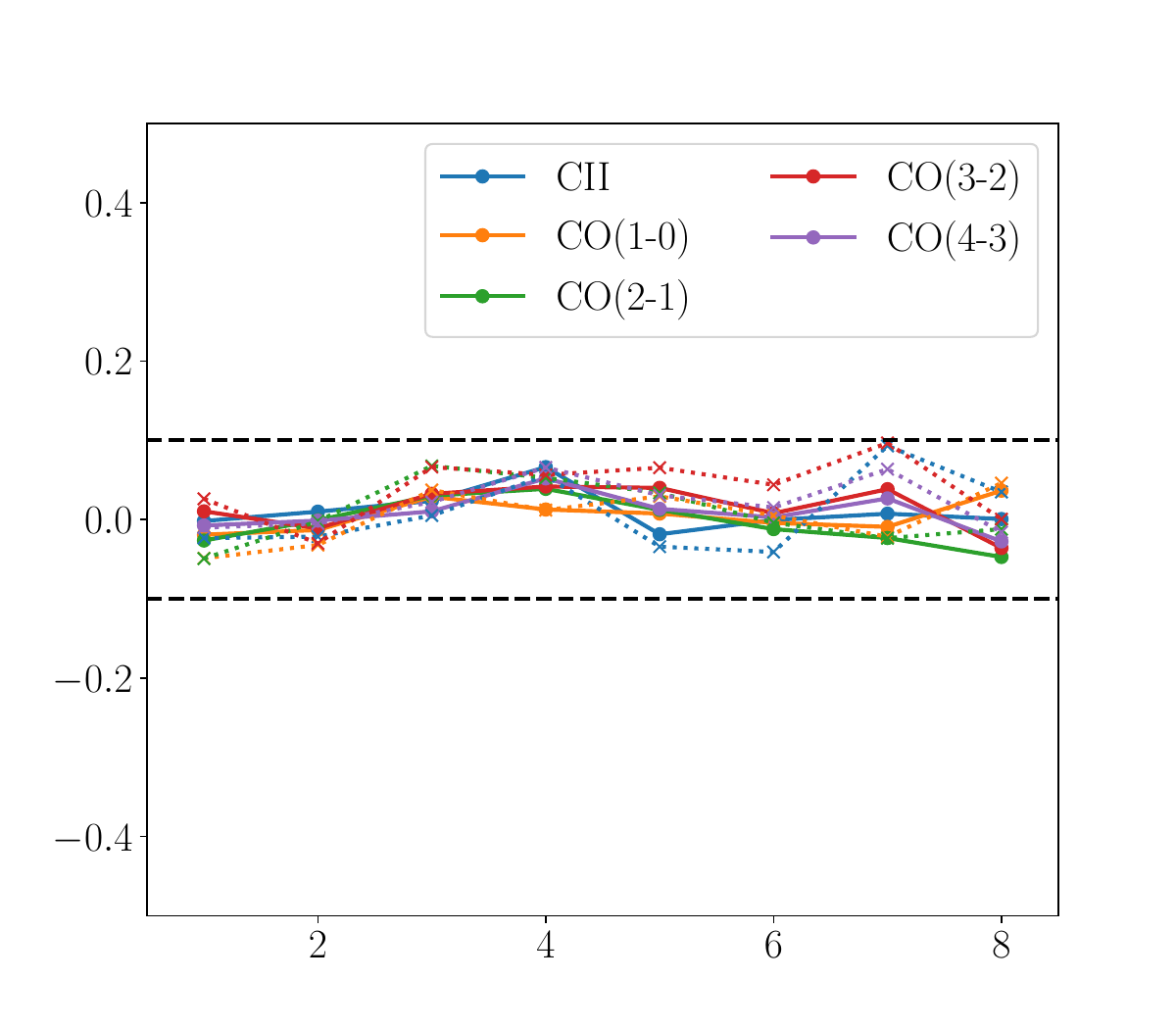}
\caption{Fractional errors between the true and emulated luminosity function moments $\left<L\right>$ (circles/solid lines) and $\left<L^2\right>$ (x's/dashed lines) for the different redshift bins between $z=1$ and $z=8$. Different emission lines are denoted by different colors, redshift bins for the same line are linked for visibility.}
\label{fig:acc}
\end{figure}

We do not consider this to be a problem, however, as these errors only affect extremely faint galaxies, which will tend not to impact most observables, or extremely bright galaxies, which are rare. To demonstrate this quantitatively, we require a specific measurement of which galaxies are bright and common enough to matter to a given observable. We thus return to our original Goal (iv), which placed a 10\% accuracy target on the \emph{moments} of the luminosity function. Moment errors for \ion{C}{ii} are given in Figure \ref{fig:dndL}, and errors for all of our modeled lines and redshifts are summarized in Figure \ref{fig:acc}. Each point denotes a sample of SAM grid-mode galaxies drawn at the target redshift, run through both the submm SAM and the emulator, and used to predict the line luminosity function and its moments. Results are shown for the first two luminosity function moments, and all fall with the 10\% target. The worst performing bin, the CO(3-2) shot noise at $z=7$, has a 9.6\% deviation between the submm SAM and the emulator.

\begin{figure}
\centering
\includegraphics[width=\columnwidth]{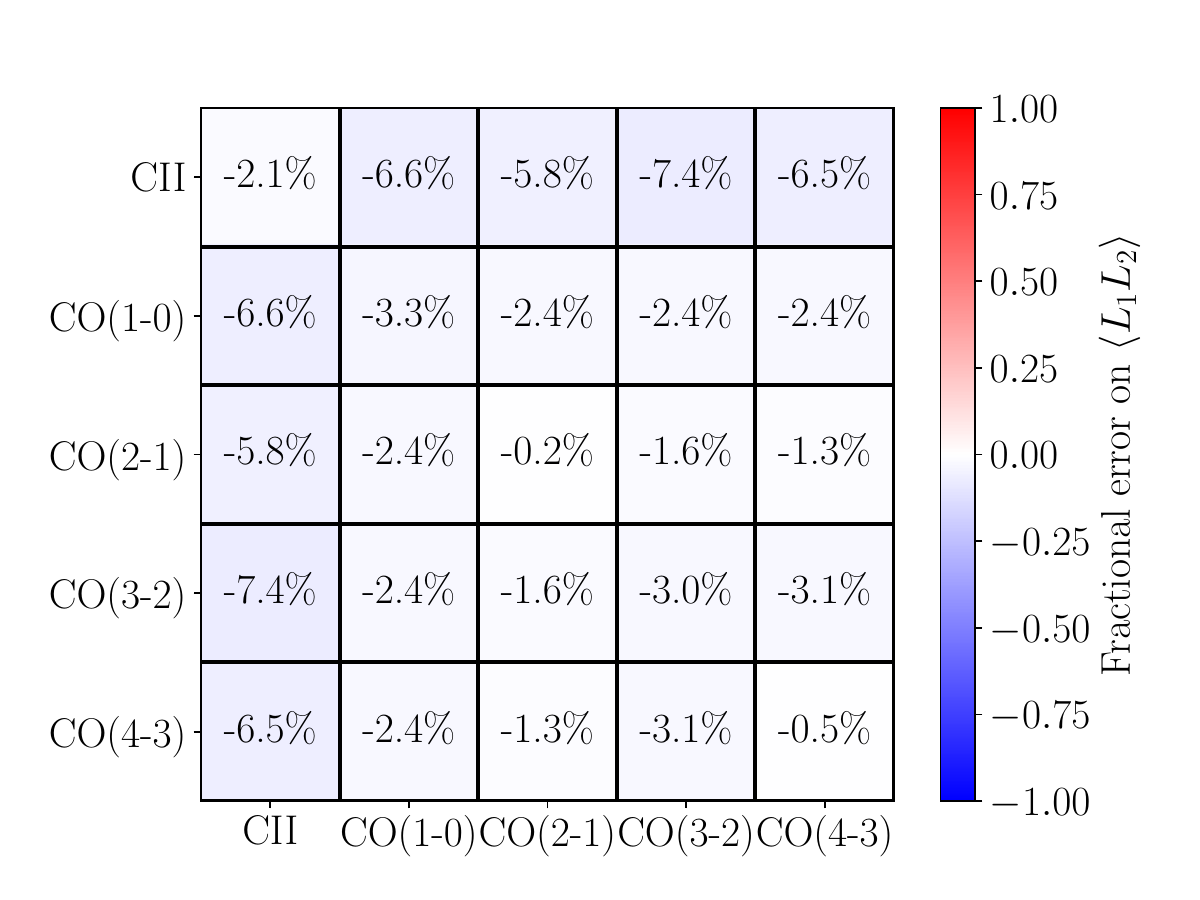}
\caption{Fractional errors on the computed cross-shot amplitudes (Eq. \ref{xshot}) between the true and emulated SC SAM validation galaxies.}
\label{fig:xacc}
\end{figure}

One of the key benefits of the submm SAM compared to other LIM modeling tools is the fact that it computes the luminosities of several lines self-consistently. We want to ensure that this behavior is preserved in the emulator, especially since we have technically trained a separate Gaussian process for each line.  As a metric for this calculation, we turn to the cross-shot noise between each pair of lines, as described in Eq. (\ref{xshot}).  Figure \ref{fig:xacc} shows a subset of the results of this test, giving the fractional error between the cross-shot amplitude predicted by the submm SAM and the emulator for the five modeled lines at $z=2$. 

For our final test, we want to check the robustness of our result by carrying out the luminosity function check on a different galaxy sample.  The reasoning behind our PCA method of generating training data was to ensure that the emulator would perform well for physically-reasonable galaxies outside of the region of $\vec{p}$ spanned by the Santa Cruz SAM, The ideal sample for this test is therefore a physically-motivated population generated by a different prescription than the SAM.  \citet{Zhang2023} explored the regions of $\vec{p}$ space populated by the Santa Cruz SAM as well as the Illustris TNG simulation, and found that both could be reproduced well by one- or two-component Gaussian Mixture Models (GMMs).  The two GMMs, however occupied qualitatively different regions of $\vec{p}$ space, suggesting the TNG galaxies as an ideal final test case for our emulator.  

\begin{figure}
\centering
\includegraphics[width=\columnwidth]{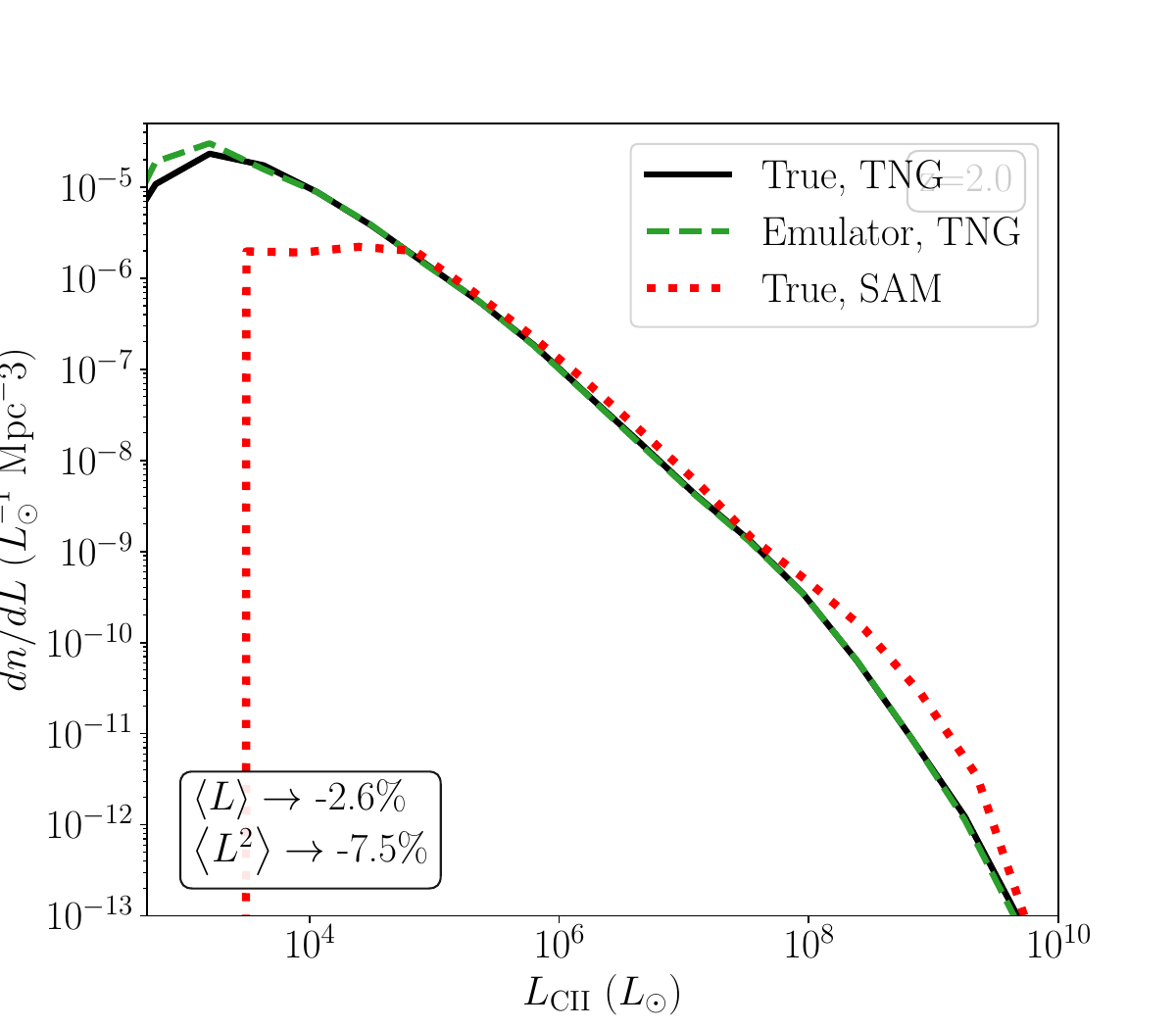}
\caption{Comparing the \ion{C}{ii} luminosity functions estimated by the submm SAM (black solid) and emulator (green dashed) for an Illustris TNG-like galaxy population at redshift $z=2$.  The Santa Cruz SAM luminosity function from Fig. \ref{fig:dndL} is shown for comparison (red dashed).  Fractional errors in the first two moments of the TNG luminosity function between the submm SAM and the emulator are given in the inset.}
\label{fig:lf_tng}
\end{figure}

For simplicity, we draw $\vec{p}$ values for a TNG-like galaxy population from the corresponding \citet{Zhang2023} GMM.  As with the SAM, the result is 1000 halos each in 100 logarithmically-spaced halo mass bins. We then run these data points through the emulator and the submm SAM to produce line luminosities, then compute the two luminosity functions as before.  Fig \ref{fig:lf_tng} shows the result for a representative example of \ion{C}{ii} emission at $z=2$.  We can see that the TNG luminosity function is indeed different than that estimated from the Santa Cruz SAM, and that the emulator nevertheless reproduces the luminosity function to the required precision. Further demonstrations of the emulator's performance on TNG-like galaxies are shown in Appendix \ref{app:TNG}.  With these tests, we show that the emulator accomplishes Goal (v).

\section{Discussion}
By meeting all of the goals defined in Section \ref{sec:emulator}, the Gaussian Process emulator we have created here should have broad utility, particularly in common with the \citet{Zhang2023} GMMs.  Though we leave actual application of the emulator to future work, we can sketch here a pair of example use cases.  First, consider the task of generating simulated line emitter catalogs from dark matter-only simulations.  Full hydrodynamical and radiative transfer simulations are of course extremely expensive compared to their dark matter counterparts, so it is common to ``paint" line emission on to dark matter halos to create a map of line emission \citep[see, e.g.,][]{Li2016,Ihle2019,Yang2022}.  For large simulation volumes extending to low halo masses, this can easily necessitate assigning luminosities to hundreds of millions of galaxies.  For this reason, the ``painting" is typically done with simple scaling models, assigning a fixed mean luminosity to halos of a given mass, and perhaps a random scatter about that mean.  

With our new tools, this process can be made much more physical. Each halo can be randomly assigned a value of $\vec{p}$ through a random draw from the GMM.  Then, that $\vec{p}$ can be fed through the emulator to produce line luminosities.  As shown in \citet{Zhang2023}, the first step will produce a galaxy population which quite closely matches either the Santa Cruz SAM or TNG, and as we have shown here, the second step will produce line luminosities in good agreement with the submm SAM.  This process would of course be possible without the emulator, but it will be many times faster with the emulator in place.

\begin{figure*}
\centering
\includegraphics[width=\textwidth]{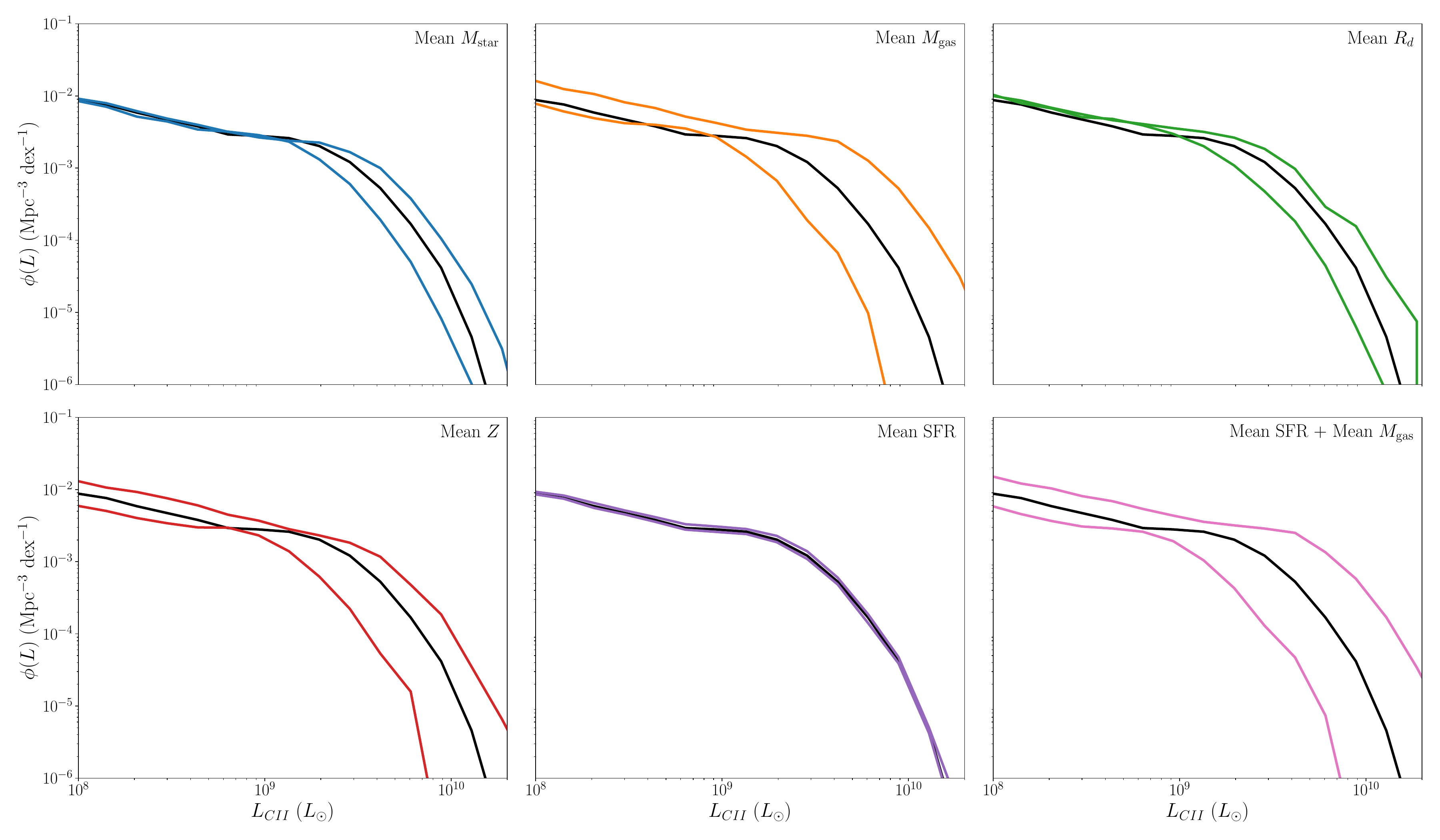}
\caption{The effect of varying the parameters of the \citet{Zhang2023} GMM on the \ion{C}{ii} luminosity function at redshift 2. Black solid lines in each panel show the default Santa Cruz SAM population, colored lines show the effect of increasing or decreasing the mean of a given parameter in the GMM by a factor of 2.  From left to right, top to bottom, parameters varied are the mean $M_{\rm star}$, $M_{\rm gas}$, $R_d$, $Z$, and SFR.  The bottom right panel shows the effect of varying $M_{\rm gas}$ and SFR simultaneously, as those parameters are expected to always be highly correlated.}
\label{fig:means}
\end{figure*}

For our second example, let us consider the reverse problem.  Say we have a measurement of several different lines from a large population of galaxies, and we want to infer something about the underlying physics.  A GMM from \citet{Zhang2023} provides a parameterized model for the abundance of galaxies as a function of $\vec{p}$, where the parameters are the mean and covariances of the Gaussian components. In principle, it is a standard inference problem to determine the best fit values of these parameters from a measurement of, say, the line luminosity function. In practice, however, such an inference would require testing a wide range of parameter values through for example a Markov-Chain Monte Carlo analysis, and generating a large sample of galaxy luminosities at each step. Again, as with all emulator applications, this would in principle be possible with the submm SAM, but the speed improvement of the emulator makes such an analysis much more practical.  As a sketch of how such an inference might proceed, Figure \ref{fig:means} shows the effect of varying the means of the GMM on the luminosity function, calculated using the emulator. The ability to rapidly test this kind of model variation is a key benefit of this work.

Our emulator procedure is of course not without limitations. As with any emulator, it is not possible in finite time to test every possible value of $\vec{p}$, even within the envelope of the Santa Cruz SAM or TNG.  Some points in Fig. \ref{fig:individual_precision} are less accurate than others, and there is no way other than statistical to know the accuracy of any specific emulator evaluation without running it through the slower submm SAM.  Thus, we primarily recommend the use of this tool for studying large, statistical ensembles of galaxies where the increased speed is most useful and the impact of a small number of hypothetical outliers is small. This is why we have emphasized the luminosity function and moment tests, because they represent the most effective use cases.  When modeling a single galaxy, or a small number of galaxies, it remains preferable to use the base submm SAM.

When performing inference problems like the one sketched above, it is also important to recognize that the emulator will always enforce a fixed line luminosity relation $L(\vec{p})$ based on a specific configuration of the submm SAM. Here, that is specifically the configuration from \citet{Yang2021}.  Varying $L(\vec{p})$ would require retuning the submm SAM and retraining the emulator.  For an example of this limitation, \citet{Breysse2022} explored a modest disagreement between the submm SAM's prediction of CO line luminosities and those measured by the millimeter-wave Intensity Mapping Experiment \citep[mmIME,][]{Keating2020}.  They found that the discrepancy could be explained either by increasing the abundance of molecular gas at high $z$, i.e. by varying the equivalent of $\vec{p}$, or by varying the H$_2$-to-$L_{\rm CO}$ ratio $\alpha_{\rm CO}$, i.e. by varying $L(\vec{p})$. The emulator would be an excellent tool for exploring the former scenario, but it would be unable to examine the latter without retraining.

\begin{figure}
\centering
\includegraphics[width=\columnwidth]{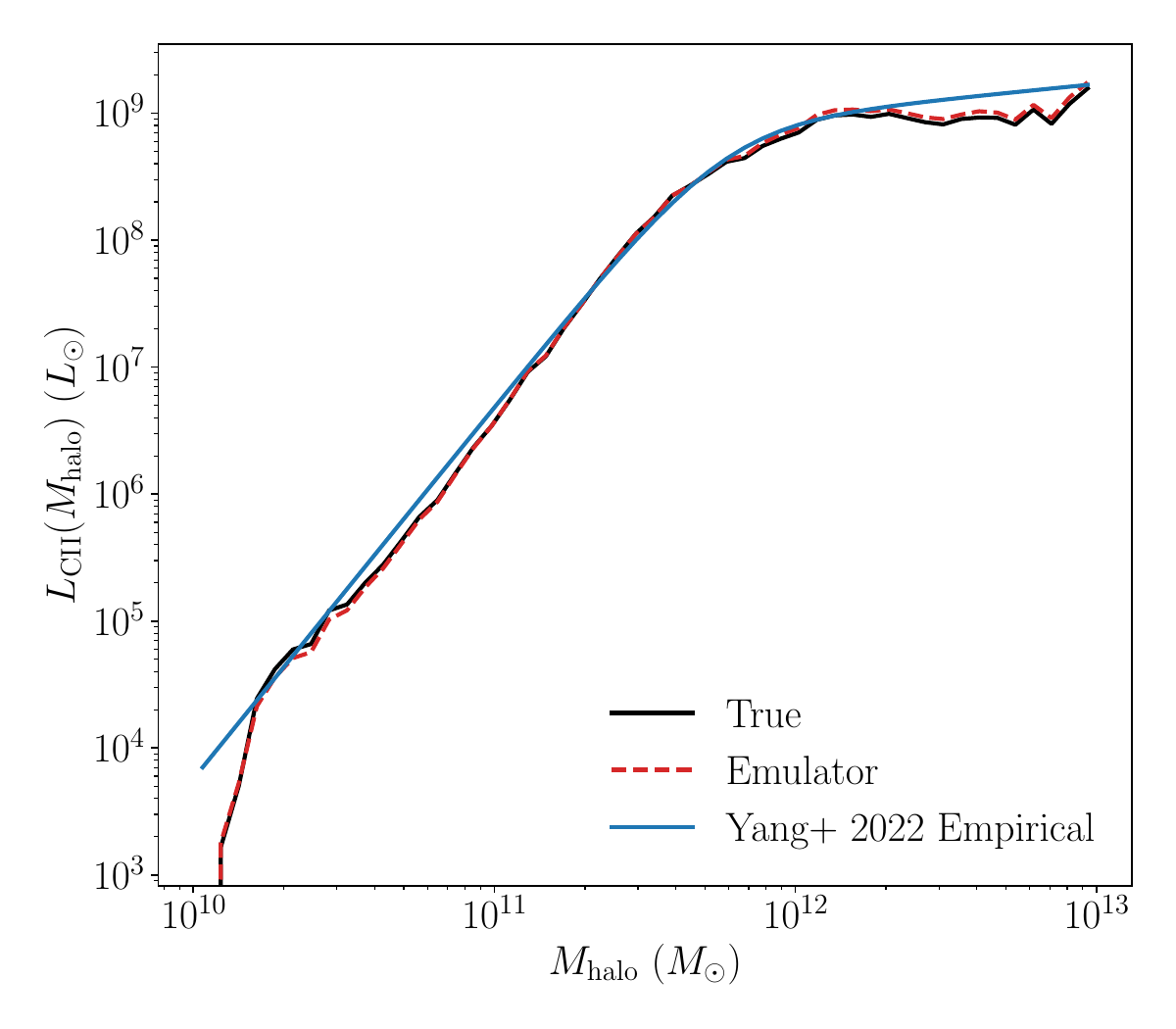}
\caption{Comparison between the \ion{C}{ii} mass-luminosity relations obtained for our submm SAM training sample (black solid), our emulated sample (red dashed), and the Y22 empirical fitting function (blue solid).}
\label{fig:Yang}
\end{figure}

Since we have created here a fast approximate analog for the Santa Cruz SAM + submm SAM, we should briefly compare our results to a similar effort in \citet[][hereafter Y22]{Yang2022}. Y22 sought to directly approximate the relationship between line luminosity and dark matter halo mass using an empirical double power law fitting function. Their result thus encompsses the full SAM+submm SAM pipeline in one step. Our emulator focuses only on the submm SAM, but by modeling all of the parameters encoded in $\vec{p}$ it captures more of the physical detail of the simulation. The tradeoff is some increased complexity, as even our lightweight emulator is more computationally complex than a double power law. Figure \ref{fig:Yang} compares the mass-luminosity relationship for the \ion{C}{ii} line at $z\sim2$ predicted by the emulator to that of the SAM + submm SAM and the Y22 fit. The three methods give quite similar results, allowing each to be used in its own optimal domain: the full submm SAM when full accuracy is worth the increased computing time, the emulator when needing to quickly capture the detailed physical model, and the Y22 fit when only the mass-luminosity relation is required.

Finally, a note on our choice of architecture.  One of our goals established at the beginning was flexibility, to create a tool which did not require access to cluster-scale computing resources.  This motivated us to both train and evaluate our emulator on CPUs.  In doing so, however, we did impose harsh limits in the number of allowable training points, and needed to train separate emulators at different redshifts.  This in turn limits the accuracy and speed of the final product.  As we have stated, we believe the result is both fast and accurate enough for a wide range of present-day use cases, but future high-precision data may require, say, $\sim1\%$ accuracy on the luminosity function moments rather than $10\%$, or require evaluation of such a large number of galaxies that $\sim10$ $\mu$s evaluation times are too slow.  Fortunately, the \texttt{gpytorch} framework we have built upon has built-in support for cluster-scale GPU training and evaluation.  In the event that future data require it, it will be straightforward to extend our method here to a much larger and more precise training set.

\section{Conclusion}
As both models and observations of the extragalactic Universe grow larger and more complex, tools like emulation become increasingly valuable. We have demonstrated here a trained GPR tool for predicting CO and \ion{C}{ii} line luminosities from high-redshift galaxies. The emulator is roughly 1000x faster than the submm SAM it was trained against, while remaining lightweight enough to run on a laptop CPU. The emulator passes a battery of validation tests, achieving percent-level accuracy in reproducing the log-luminosity of the CO and \ion{C}{ii} lines emitted by simulated galaxies.  Population-level statistics are also recovered well, with the moments of the line luminosity functions recovered with sub-10\% errors. This level of accuracy is easily sufficient for the modeling of current-generation intensity mapping data.  These validation requirements were met for two different simulated galaxy populations, one generated by the SC SAM, one designed to replicate Illustris TNG.  The speed and accuracy of the emulation means that it can be readily applied to a broad range of inference tasks. 

When combined with a Gaussian mixture model like that of Z23, we can quickly and efficiently generate a full sample of realistic line emitters starting from only dark matter halos. Alternatively, our line emission emulator can be combined with more sophisticated emulators that predict the necessary galaxy physical properties, trained on either semi-analytic models or numerical hydrodynamic simulations \citep[e.g.][]{Jespersen2022,Chuang2024}. This work is readily scalable to include other lines as well, simply by training new GPR batches.  

\section*{Acknowledgements}
PCB was supported by the US Department of Energy under Grant DE-SC0025879. ARP was supported by NASA under award numbers 80NSSC18K1014, NNH17ZDA001N, and 80NSSC22K0666, and by the NSF under award number 2108411. The Flatiron Institute is supported by the Simons Foundation.



\bibliographystyle{mnras}
\bibliography{example} 

@ARTICLE{Zhang2023,
       author = {{Zhang}, Yucheng and {Pullen}, Anthony R. and {Somerville}, Rachel S. and {Breysse}, Patrick C. and {Forbes}, John C. and {Yang}, Shengqi and {Li}, Yin and {Maniyar}, Abhishek S.},
        title = "{Characterizing the Conditional Galaxy Property Distribution Using Gaussian Mixture Models}",
      journal = {\apj},
         year = 2023,
        month = jun,
       volume = {950},
       number = {2},
          eid = {159},
        pages = {159},
          doi = {10.3847/1538-4357/accb90},
archivePrefix = {arXiv},
       eprint = {2302.11166},
 primaryClass = {astro-ph.GA},
       adsurl = {https://ui.adsabs.harvard.edu/abs/2023ApJ...950..159Z}
}

@ARTICLE{Aigrain2023,
       author = {{Aigrain}, Suzanne and {Foreman-Mackey}, Daniel},
        title = "{Gaussian Process Regression for Astronomical Time Series}",
      journal = {\araa},
         year = 2023,
        month = aug,
       volume = {61},
        pages = {329-371},
          doi = {10.1146/annurev-astro-052920-103508},
archivePrefix = {arXiv},
       eprint = {2209.08940},
 primaryClass = {astro-ph.IM},
       adsurl = {https://ui.adsabs.harvard.edu/abs/2023ARA&A..61..329A}
}

@ARTICLE{gpytorch,
       author = {{Gardner}, Jacob R. and {Pleiss}, Geoff and {Bindel}, David and {Weinberger}, Kilian Q. and {Wilson}, Andrew Gordon},
        title = "{GPyTorch: Blackbox Matrix-Matrix Gaussian Process Inference with GPU Acceleration}",
      journal = {arXiv e-prints},
         year = 2018,
        month = sep,
          eid = {arXiv:1809.11165},
        pages = {arXiv:1809.11165},
          doi = {10.48550/arXiv.1809.11165},
archivePrefix = {arXiv},
       eprint = {1809.11165},
 primaryClass = {cs.LG},
       adsurl = {https://ui.adsabs.harvard.edu/abs/2018arXiv180911165G}
}

@ARTICLE{Bernal2022,
       author = {{Bernal}, Jos{\'e} Luis and {Kovetz}, Ely D.},
        title = "{Line-intensity mapping: theory review with a focus on star-formation lines}",
      journal = {\aapr},
         year = 2022,
        month = dec,
       volume = {30},
       number = {1},
          eid = {5},
        pages = {5},
          doi = {10.1007/s00159-022-00143-0},
archivePrefix = {arXiv},
       eprint = {2206.15377},
 primaryClass = {astro-ph.CO},
       adsurl = {https://ui.adsabs.harvard.edu/abs/2022A&ARv..30....5B}
}

@ARTICLE{Somerville2015,
       author = {{Somerville}, Rachel S. and {Popping}, Gerg{\"o} and {Trager}, Scott C.},
        title = "{Star formation in semi-analytic galaxy formation models with multiphase gas}",
      journal = {\mnras},
         year = 2015,
        month = nov,
       volume = {453},
       number = {4},
        pages = {4337-4367},
          doi = {10.1093/mnras/stv1877},
archivePrefix = {arXiv},
       eprint = {1503.00755},
 primaryClass = {astro-ph.GA},
       adsurl = {https://ui.adsabs.harvard.edu/abs/2015MNRAS.453.4337S}
}

@ARTICLE{Gnedin2011,
       author = {{Gnedin}, Nickolay Y. and {Kravtsov}, Andrey V.},
        title = "{Environmental Dependence of the Kennicutt-Schmidt Relation in Galaxies}",
      journal = {\apj},
         year = 2011,
        month = feb,
       volume = {728},
       number = {2},
          eid = {88},
        pages = {88},
          doi = {10.1088/0004-637X/728/2/88},
archivePrefix = {arXiv},
       eprint = {1004.0003},
 primaryClass = {astro-ph.CO},
       adsurl = {https://ui.adsabs.harvard.edu/abs/2011ApJ...728...88G}
}

@ARTICLE{Popping2019,
       author = {{Popping}, Gerg{\"o} and {Narayanan}, Desika and {Somerville}, Rachel S. and {Faisst}, Andreas L. and {Krumholz}, Mark R.},
        title = "{The art of modelling CO, [C I], and [C II] in cosmological galaxy formation models}",
      journal = {\mnras},
         year = 2019,
        month = feb,
       volume = {482},
       number = {4},
        pages = {4906-4932},
          doi = {10.1093/mnras/sty2969},
archivePrefix = {arXiv},
       eprint = {1805.11093},
 primaryClass = {astro-ph.GA},
       adsurl = {https://ui.adsabs.harvard.edu/abs/2019MNRAS.482.4906P}
}

@ARTICLE{Yang2021,
       author = {{Yang}, Shengqi and {Somerville}, Rachel S. and {Pullen}, Anthony R. and {Popping}, Gerg{\"o} and {Breysse}, Patrick C. and {Maniyar}, Abhishek S.},
        title = "{Multitracer Cosmological Line Intensity Mapping Mock Light-cone Simulation}",
      journal = {\apj},
         year = 2021,
        month = apr,
       volume = {911},
       number = {2},
          eid = {132},
        pages = {132},
          doi = {10.3847/1538-4357/abec75},
archivePrefix = {arXiv},
       eprint = {2009.11933},
 primaryClass = {astro-ph.GA},
       adsurl = {https://ui.adsabs.harvard.edu/abs/2021ApJ...911..132Y}
}

@ARTICLE{Springel2018,
       author = {{Springel}, Volker and {Pakmor}, R{\"u}diger and {Pillepich}, Annalisa and {Weinberger}, Rainer and {Nelson}, Dylan and {Hernquist}, Lars and {Vogelsberger}, Mark and {Genel}, Shy and {Torrey}, Paul and {Marinacci}, Federico and {Naiman}, Jill},
        title = "{First results from the IllustrisTNG simulations: matter and galaxy clustering}",
      journal = {\mnras},
         year = 2018,
        month = mar,
       volume = {475},
       number = {1},
        pages = {676-698},
          doi = {10.1093/mnras/stx3304},
archivePrefix = {arXiv},
       eprint = {1707.03397},
 primaryClass = {astro-ph.GA},
       adsurl = {https://ui.adsabs.harvard.edu/abs/2018MNRAS.475..676S}
}

@ARTICLE{Marinacci2018,
       author = {{Marinacci}, Federico and {Vogelsberger}, Mark and {Pakmor}, R{\"u}diger and {Torrey}, Paul and {Springel}, Volker and {Hernquist}, Lars and {Nelson}, Dylan and {Weinberger}, Rainer and {Pillepich}, Annalisa and {Naiman}, Jill and {Genel}, Shy},
        title = "{First results from the IllustrisTNG simulations: radio haloes and magnetic fields}",
      journal = {\mnras},
         year = 2018,
        month = nov,
       volume = {480},
       number = {4},
        pages = {5113-5139},
          doi = {10.1093/mnras/sty2206},
archivePrefix = {arXiv},
       eprint = {1707.03396},
 primaryClass = {astro-ph.CO},
       adsurl = {https://ui.adsabs.harvard.edu/abs/2018MNRAS.480.5113M}
}

@ARTICLE{Nelson2018,
       author = {{Nelson}, Dylan and {Pillepich}, Annalisa and {Springel}, Volker and {Weinberger}, Rainer and {Hernquist}, Lars and {Pakmor}, R{\"u}diger and {Genel}, Shy and {Torrey}, Paul and {Vogelsberger}, Mark and {Kauffmann}, Guinevere and {Marinacci}, Federico and {Naiman}, Jill},
        title = "{First results from the IllustrisTNG simulations: the galaxy colour bimodality}",
      journal = {\mnras},
         year = 2018,
        month = mar,
       volume = {475},
       number = {1},
        pages = {624-647},
          doi = {10.1093/mnras/stx3040},
archivePrefix = {arXiv},
       eprint = {1707.03395},
 primaryClass = {astro-ph.GA},
       adsurl = {https://ui.adsabs.harvard.edu/abs/2018MNRAS.475..624N}
}

@ARTICLE{Naiman2018,
       author = {{Naiman}, Jill P. and {Pillepich}, Annalisa and {Springel}, Volker and {Ramirez-Ruiz}, Enrico and {Torrey}, Paul and {Vogelsberger}, Mark and {Pakmor}, R{\"u}diger and {Nelson}, Dylan and {Marinacci}, Federico and {Hernquist}, Lars and {Weinberger}, Rainer and {Genel}, Shy},
        title = "{First results from the IllustrisTNG simulations: a tale of two elements - chemical evolution of magnesium and europium}",
      journal = {\mnras},
         year = 2018,
        month = jun,
       volume = {477},
       number = {1},
        pages = {1206-1224},
          doi = {10.1093/mnras/sty618},
archivePrefix = {arXiv},
       eprint = {1707.03401},
 primaryClass = {astro-ph.GA},
       adsurl = {https://ui.adsabs.harvard.edu/abs/2018MNRAS.477.1206N}
}

@ARTICLE{Ihle2019,
       author = {{Ihle}, H.~T. and {Chung}, D. and {Stein}, G. and {Alvarez}, M. and {Bond}, J.~R. and {Breysse}, P.~C. and {Cleary}, K.~A. and {Eriksen}, H.~K. and {Foss}, M.~K. and {Gundersen}, J.~O. and {Harper}, S. and {Murray}, N. and {Padmanabhan}, H. and {Viero}, M.~P. and {Wehus}, I.~K. and {COMAP Collaboration}},
        title = "{Joint Power Spectrum and Voxel Intensity Distribution Forecast on the CO Luminosity Function with COMAP}",
      journal = {\apj},
         year = 2019,
        month = jan,
       volume = {871},
       number = {1},
          eid = {75},
        pages = {75},
          doi = {10.3847/1538-4357/aaf4bc},
archivePrefix = {arXiv},
       eprint = {1808.07487},
 primaryClass = {astro-ph.CO},
       adsurl = {https://ui.adsabs.harvard.edu/abs/2019ApJ...871...75I}
}

@ARTICLE{Yang2022,
       author = {{Yang}, Shengqi and {Popping}, Gerg{\"o} and {Somerville}, Rachel S. and {Pullen}, Anthony R. and {Breysse}, Patrick C. and {Maniyar}, Abhishek S.},
        title = "{An Empirical Representation of a Physical Model for the ISM [C II], CO, and [C I] Emission at Redshift 1 {\ensuremath{\leq}} z {\ensuremath{\leq}} 9}",
      journal = {\apj},
         year = 2022,
        month = apr,
       volume = {929},
       number = {2},
          eid = {140},
        pages = {140},
          doi = {10.3847/1538-4357/ac5d57},
archivePrefix = {arXiv},
       eprint = {2108.07716},
 primaryClass = {astro-ph.GA},
       adsurl = {https://ui.adsabs.harvard.edu/abs/2022ApJ...929..140Y}
}

@ARTICLE{Breysse2022,
       author = {{Breysse}, Patrick C. and {Yang}, Shengqi and {Somerville}, Rachel S. and {Pullen}, Anthony R. and {Popping}, Gerg{\"o} and {Maniyar}, Abhishek S.},
        title = "{On Estimating the Cosmic Molecular Gas Density from CO Line Intensity Mapping Observations}",
      journal = {\apj},
         year = 2022,
        month = apr,
       volume = {929},
       number = {1},
          eid = {30},
        pages = {30},
          doi = {10.3847/1538-4357/ac5a46},
archivePrefix = {arXiv},
       eprint = {2106.14904},
 primaryClass = {astro-ph.CO},
       adsurl = {https://ui.adsabs.harvard.edu/abs/2022ApJ...929...30B}
}

@ARTICLE{Keating2020,
       author = {{Keating}, Garrett K. and {Marrone}, Daniel P. and {Bower}, Geoffrey C. and {Keenan}, Ryan P.},
        title = "{An Intensity Mapping Detection of Aggregate CO Line Emission at 3 mm}",
      journal = {\apj},
         year = 2020,
        month = oct,
       volume = {901},
       number = {2},
          eid = {141},
        pages = {141},
          doi = {10.3847/1538-4357/abb08e},
archivePrefix = {arXiv},
       eprint = {2008.08087},
 primaryClass = {astro-ph.GA},
       adsurl = {https://ui.adsabs.harvard.edu/abs/2020ApJ...901..141K}
}

@ARTICLE{s2_III,
       author = {{Chung}, D.~T. and {Breysse}, P.~C. and {Cleary}, K.~A. and {Dunne}, D.~A. and {Lunde}, J.~G.~S. and {Padmanabhan}, H. and {Stutzer}, N. -O. and {Tolgay}, D. and {Bond}, J.~R. and {Church}, S.~E. and {Eriksen}, H.~K. and {Gaier}, T. and {Gundersen}, J.~O. and {Harper}, S.~E. and {Harris}, A.~I. and {Hobbs}, R. and {Ihle}, H.~T. and {Kim}, J. and {Lamb}, J.~W. and {Lawrence}, C.~R. and {Murray}, N. and {Pearson}, T.~J. and {Philip}, L. and {Readhead}, A.~C.~S. and {Rennie}, T.~J. and {Wehus}, I.~K. and {Woody}, D.~P. and {COMAP Collaboration}},
        title = "{COMAP Pathfinder {\textendash} Season 2 results: III. Implications for cosmic molecular gas content at z{\ensuremath{\sim}}3}",
      journal = {\aap},
         year = 2024,
        month = nov,
       volume = {691},
          eid = {A337},
        pages = {A337},
          doi = {10.1051/0004-6361/202451122},
archivePrefix = {arXiv},
       eprint = {2406.07512},
 primaryClass = {astro-ph.CO},
       adsurl = {https://ui.adsabs.harvard.edu/abs/2024A&A...691A.337C}
}

@ARTICLE{s2_II,
       author = {{Stutzer}, N. -O. and {Lunde}, J.~G.~S. and {Breysse}, P.~C. and {Chung}, D.~T. and {Cleary}, K.~A. and {Dunne}, D.~A. and {Eriksen}, H.~K. and {Ihle}, H.~T. and {Padmanabhan}, H. and {Tolgay}, D. and {Wehus}, I.~K. and {Bond}, J.~R. and {Church}, S.~E. and {Gaier}, T. and {Gundersen}, J.~O. and {Harris}, A.~I. and {Harper}, S.~E. and {Hobbs}, R. and {Kim}, J. and {Lamb}, J.~W. and {Lawrence}, C.~R. and {Murray}, N. and {Pearson}, T.~J. and {Philip}, L. and {Readhead}, A.~C.~S. and {Rennie}, T.~J. and {Woody}, D.~P.},
        title = "{COMAP Pathfinder {\textendash} Season 2 results: II. Updated constraints on the CO(1{\textendash}0) power spectrum}",
      journal = {\aap},
         year = 2024,
        month = nov,
       volume = {691},
          eid = {A336},
        pages = {A336},
          doi = {10.1051/0004-6361/202451123},
archivePrefix = {arXiv},
       eprint = {2406.07511},
 primaryClass = {astro-ph.CO},
       adsurl = {https://ui.adsabs.harvard.edu/abs/2024A&A...691A.336S}
}

@ARTICLE{s2_I,
       author = {{Lunde}, J.~G.~S. and {Stutzer}, N. -O. and {Breysse}, P.~C. and {Chung}, D.~T. and {Cleary}, K.~A. and {Dunne}, D.~A. and {Eriksen}, H.~K. and {Harper}, S.~E. and {Ihle}, H.~T. and {Lamb}, J.~W. and {Pearson}, T.~J. and {Philip}, L. and {Wehus}, I.~K. and {Woody}, D.~P. and {Bond}, J.~R. and {Church}, S.~E. and {Gaier}, T. and {Gundersen}, J.~O. and {Harris}, A.~I. and {Hobbs}, R. and {Kim}, J. and {Lawrence}, C.~R. and {Murray}, N. and {Padmanabhan}, H. and {Readhead}, A.~C.~S. and {Rennie}, T.~J. and {Tolgay}, D. and {COMAP Collaboration}},
        title = "{COMAP Pathfinder {\textendash} Season 2 results: I. Improved data selection and processing}",
      journal = {\aap},
         year = 2024,
        month = nov,
       volume = {691},
          eid = {A335},
        pages = {A335},
          doi = {10.1051/0004-6361/202451121},
archivePrefix = {arXiv},
       eprint = {2406.07510},
 primaryClass = {astro-ph.CO},
       adsurl = {https://ui.adsabs.harvard.edu/abs/2024A&A...691A.335L}
}

@ARTICLE{Keating2016,
       author = {{Keating}, Garrett K. and {Marrone}, Daniel P. and {Bower}, Geoffrey C. and {Leitch}, Erik and {Carlstrom}, John E. and {DeBoer}, David R.},
        title = "{COPSS II: The Molecular Gas Content of Ten Million Cubic Megaparsecs at Redshift z {\ensuremath{\sim}} 3}",
      journal = {\apj},
         year = 2016,
        month = oct,
       volume = {830},
       number = {1},
          eid = {34},
        pages = {34},
          doi = {10.3847/0004-637X/830/1/34},
archivePrefix = {arXiv},
       eprint = {1605.03971},
 primaryClass = {astro-ph.GA},
       adsurl = {https://ui.adsabs.harvard.edu/abs/2016ApJ...830...34K}
}

@ARTICLE{Yang2019,
       author = {{Yang}, Shengqi and {Pullen}, Anthony R. and {Switzer}, Eric R.},
        title = "{Evidence for C II diffuse line emission at redshift z {\ensuremath{\sim}} 2.6}",
      journal = {\mnras},
         year = 2019,
        month = oct,
       volume = {489},
       number = {1},
        pages = {L53-L57},
          doi = {10.1093/mnrasl/slz126},
archivePrefix = {arXiv},
       eprint = {1904.01180},
 primaryClass = {astro-ph.CO},
       adsurl = {https://ui.adsabs.harvard.edu/abs/2019MNRAS.489L..53Y}
}

@ARTICLE{Bowman2022,
       author = {{Bowman}, Dominic M. and {Dorn-Wallenstein}, Trevor Z.},
        title = "{Photometric detection of internal gravity waves in upper main-sequence stars. III. Comparison of amplitude spectrum fitting and Gaussian process regression using CELERITE2}",
      journal = {\aap},
         year = 2022,
        month = dec,
       volume = {668},
          eid = {A134},
        pages = {A134},
          doi = {10.1051/0004-6361/202243545},
archivePrefix = {arXiv},
       eprint = {2211.08347},
 primaryClass = {astro-ph.SR},
       adsurl = {https://ui.adsabs.harvard.edu/abs/2022A&A...668A.134B}
}

@ARTICLE{Larsen2024,
       author = {{Larsen}, Bjorn and {Mingarelli}, Chiara M.~F. and {Hazboun}, Jeffrey S. and {Chalumeau}, Aur{\'e}lien and {Good}, Deborah C. and {Simon}, Joseph and {Agazie}, Gabriella and {Anumarlapudi}, Akash and {Archibald}, Anne M. and {Arzoumanian}, Zaven and {Baker}, Paul T. and {Brook}, Paul R. and {Cromartie}, H. Thankful and {Crowter}, Kathryn and {DeCesar}, Megan E. and {Demorest}, Paul B. and {Dolch}, Timothy and {Ferrara}, Elizabeth C. and {Fiore}, William and {Fonseca}, Emmanuel and {Freedman}, Gabriel E. and {Garver-Daniels}, Nate and {Gentile}, Peter A. and {Glaser}, Joseph and {Jennings}, Ross J. and {Jones}, Megan L. and {Kaplan}, David L. and {Kerr}, Matthew and {Lam}, Michael T. and {Lorimer}, Duncan R. and {Luo}, Jing and {Lynch}, Ryan S. and {McEwen}, Alexander and {McLaughlin}, Maura A. and {McMann}, Natasha and {Meyers}, Bradley W. and {Ng}, Cherry and {Nice}, David J. and {Pennucci}, Timothy T. and {Perera}, Benetge B.~P. and {Pol}, Nihan S. and {Radovan}, Henri A. and {Ransom}, Scott M. and {Ray}, Paul S. and {Schmiedekamp}, Ann and {Schmiedekamp}, Carl and {Shapiro-Albert}, Brent J. and {Stairs}, Ingrid H. and {Stovall}, Kevin and {Susobhanan}, Abhimanyu and {Swiggum}, Joseph K. and {Wahl}, Haley M. and {Champion}, David J. and {Cognard}, Isma{\"e}l and {Guillemot}, Lucas and {Hu}, Huanchen and {Keith}, Michael J. and {Liu}, Kuo and {McKee}, James W. and {Parthasarathy}, Aditya and {Perrodin}, Delphine and {Possenti}, Andrea and {Shaifullah}, Golam M. and {Theureau}, Gilles},
        title = "{The NANOGrav 15 yr Data Set: Chromatic Gaussian Process Noise Models for Six Pulsars}",
      journal = {\apj},
         year = 2024,
        month = sep,
       volume = {972},
       number = {1},
          eid = {49},
        pages = {49},
          doi = {10.3847/1538-4357/ad5291},
archivePrefix = {arXiv},
       eprint = {2405.14941},
 primaryClass = {astro-ph.HE},
       adsurl = {https://ui.adsabs.harvard.edu/abs/2024ApJ...972...49L}
}

@ARTICLE{Zhang2023psr,
       author = {{Zhang}, Haiyun and {Yan}, Dahai and {Zhang}, Li},
        title = "{Gaussian Process Modeling Blazar Multiwavelength Variability: Indirectly Resolving Jet Structure}",
      journal = {\apj},
         year = 2023,
        month = feb,
       volume = {944},
       number = {1},
          eid = {103},
        pages = {103},
          doi = {10.3847/1538-4357/acafe5},
archivePrefix = {arXiv},
       eprint = {2301.01025},
 primaryClass = {astro-ph.HE},
       adsurl = {https://ui.adsabs.harvard.edu/abs/2023ApJ...944..103Z}
}

@ARTICLE{Acharya2024,
       author = {{Acharya}, Anshuman and {Mertens}, Florent and {Ciardi}, Benedetta and {Ghara}, Raghunath and {Koopmans}, L{\'e}on V.~E. and {Zaroubi}, Saleem},
        title = "{Revised LOFAR upper limits on the 21-cm signal power spectrum at z {\ensuremath{\approx}} 9.1 using machine learning and gaussian process regression}",
      journal = {\mnras},
         year = 2024,
        month = oct,
       volume = {534},
       number = {1},
        pages = {L30-L34},
          doi = {10.1093/mnrasl/slae078},
archivePrefix = {arXiv},
       eprint = {2408.10051},
 primaryClass = {astro-ph.CO},
       adsurl = {https://ui.adsabs.harvard.edu/abs/2024MNRAS.534L..30A}
}

@ARTICLE{2016MNRAS.457.4340K,
       author = {{Klypin}, Anatoly and {Yepes}, Gustavo and {Gottl{\"o}ber}, Stefan and {Prada}, Francisco and {He{\ss}}, Steffen},
        title = "{MultiDark simulations: the story of dark matter halo concentrations and density profiles}",
      journal = {\mnras},
         year = 2016,
        month = apr,
       volume = {457},
       number = {4},
        pages = {4340-4359},
          doi = {10.1093/mnras/stw248},
archivePrefix = {arXiv},
       eprint = {1411.4001},
 primaryClass = {astro-ph.CO},
       adsurl = {https://ui.adsabs.harvard.edu/abs/2016MNRAS.457.4340K}
}

@ARTICLE{1999MNRAS.310.1087S,
       author = {{Somerville}, Rachel S. and {Primack}, Joel R.},
        title = "{Semi-analytic modelling of galaxy formation: the local Universe}",
      journal = {\mnras},
         year = "1999",
        month = "Dec",
       volume = {310},
       number = {4},
        pages = {1087-1110},
          doi = {10.1046/j.1365-8711.1999.03032.x},
archivePrefix = {arXiv},
       eprint = {astro-ph/9802268},
 primaryClass = {astro-ph},
       adsurl = {https://ui.adsabs.harvard.edu/abs/1999MNRAS.310.1087S}
}

@ARTICLE{2008MNRAS.391..481S,
       author = {{Somerville}, Rachel S. and {Hopkins}, Philip F. and {Cox}, Thomas J. and
         {Robertson}, Brant E. and {Hernquist}, Lars},
        title = "{A semi-analytic model for the co-evolution of galaxies, black holes and active galactic nuclei}",
      journal = {\mnras},
         year = "2008",
        month = "Dec",
       volume = {391},
       number = {2},
        pages = {481-506},
          doi = {10.1111/j.1365-2966.2008.13805.x},
archivePrefix = {arXiv},
       eprint = {0808.1227},
 primaryClass = {astro-ph},
       adsurl = {https://ui.adsabs.harvard.edu/abs/2008MNRAS.391..481S}
}

@ARTICLE{2012MNRAS.423.1992S,
       author = {{Somerville}, Rachel S. and {Gilmore}, Rudy C. and {Primack}, Joel R. and
         {Dom{\'\i}nguez}, Alberto},
        title = "{Galaxy properties from the ultraviolet to the far-infrared: {\ensuremath{\Lambda}} cold dark matter models confront observations}",
      journal = {\mnras},
         year = "2012",
        month = "Jul",
       volume = {423},
       number = {3},
        pages = {1992-2015},
          doi = {10.1111/j.1365-2966.2012.20490.x},
archivePrefix = {arXiv},
       eprint = {1104.0669},
 primaryClass = {astro-ph.CO},
       adsurl = {https://ui.adsabs.harvard.edu/abs/2012MNRAS.423.1992S}
}

@ARTICLE{2014MNRAS.444..942P,
       author = {{Porter}, L.~A. and {Somerville}, R.~S. and {Primack}, J.~R. and
         {Johansson}, P.~H.},
        title = "{Understanding the structural scaling relations of early-type galaxies}",
      journal = {\mnras},
         year = 2014,
        month = oct,
       volume = {444},
       number = {1},
        pages = {942-960},
          doi = {10.1093/mnras/stu1434},
archivePrefix = {arXiv},
       eprint = {1407.0594},
 primaryClass = {astro-ph.GA},
       adsurl = {https://ui.adsabs.harvard.edu/abs/2014MNRAS.444..942P}
}

@ARTICLE{2014MNRAS.442.2398P,
       author = {{Popping}, Gerg{\"o} and {Somerville}, Rachel S. and {Trager}, Scott C.},
        title = "{Evolution of the atomic and molecular gas content of galaxies}",
      journal = {\mnras},
         year = 2014,
        month = aug,
       volume = {442},
       number = {3},
        pages = {2398-2418},
          doi = {10.1093/mnras/stu991},
archivePrefix = {arXiv},
       eprint = {1308.6764},
 primaryClass = {astro-ph.CO},
       adsurl = {https://ui.adsabs.harvard.edu/abs/2014MNRAS.442.2398P}
}

@ARTICLE{Somerville:2021,
       author = {{Somerville}, Rachel S. and {Olsen}, Charlotte and {Yung}, L.~Y. Aaron and {Pacifici}, Camilla and {Ferguson}, Henry C. and {Behroozi}, Peter and {Osborne}, Shannon and {Wechsler}, Risa H. and {Pandya}, Viraj and {Faber}, Sandra M. and {Primack}, Joel R. and {Dekel}, Avishai},
        title = "{Mock light-cones and theory friendly catalogues for the CANDELS survey}",
      journal = {\mnras},
         year = 2021,
        month = apr,
       volume = {502},
       number = {4},
        pages = {4858-4876},
          doi = {10.1093/mnras/stab231},
archivePrefix = {arXiv},
       eprint = {2102.00108},
 primaryClass = {astro-ph.GA},
       adsurl = {https://ui.adsabs.harvard.edu/abs/2021MNRAS.502.4858S}
}

@ARTICLE{1999MNRAS.305....1S,
       author = {{Somerville}, Rachel S. and {Kolatt}, Tsafrir S.},
        title = "{How to plant a merger tree}",
      journal = {\mnras},
         year = "1999",
        month = "May",
       volume = {305},
       number = {1},
        pages = {1-14},
          doi = {10.1046/j.1365-8711.1999.02154.x},
archivePrefix = {arXiv},
       eprint = {astro-ph/9711080},
 primaryClass = {astro-ph},
       adsurl = {https://ui.adsabs.harvard.edu/abs/1999MNRAS.305....1S}
}

@ARTICLE{2019MNRAS.483.2983Y,
       author = {{Yung}, L.~Y. Aaron and {Somerville}, Rachel S. and
         {Finkelstein}, Steven L. and {Popping}, Gerg{\"o} and
         {Dav{\'e}}, Romeel},
        title = "{Semi-analytic forecasts for JWST - I. UV luminosity functions at z = 4-10}",
      journal = {\mnras},
         year = 2019,
        month = mar,
       volume = {483},
       number = {3},
        pages = {2983-3006},
          doi = {10.1093/mnras/sty3241},
archivePrefix = {arXiv},
       eprint = {1803.09761},
 primaryClass = {astro-ph.GA},
       adsurl = {https://ui.adsabs.harvard.edu/abs/2019MNRAS.483.2983Y}
}

@ARTICLE{2019MNRAS.490.2855Y,
       author = {{Yung}, L.~Y. Aaron and {Somerville}, Rachel S. and
         {Popping}, Gerg{\"o} and {Finkelstein}, Steven L. and
         {Ferguson}, Harry C. and {Dav{\'e}}, Romeel},
        title = "{Semi-analytic forecasts for JWST - II. Physical properties and scaling relations for galaxies at z = 4-10}",
      journal = {\mnras},
         year = 2019,
        month = dec,
       volume = {490},
       number = {2},
        pages = {2855-2879},
          doi = {10.1093/mnras/stz2755},
archivePrefix = {arXiv},
       eprint = {1901.05964},
 primaryClass = {astro-ph.GA},
       adsurl = {https://ui.adsabs.harvard.edu/abs/2019MNRAS.490.2855Y}
}

@ARTICLE{2019ApJ...882..137P,
       author = {{Popping}, Gerg{\"o} and {Pillepich}, Annalisa and
         {Somerville}, Rachel S. and {Decarli}, Roberto and {Walter}, Fabian and
         {Aravena}, Manuel and {Carilli}, Chris and {Cox}, Pierre and
         {Nelson}, Dylan and {Riechers}, Dominik and {Weiss}, Axel and
         {Boogaard}, Leindert and {Bouwens}, Richard and {Contini}, Thierry and
         {Cortes}, Paulo C. and {da Cunha}, Elisabete and {Daddi}, Emanuele and
         {D{\'\i}az-Santos}, Tanio and {Diemer}, Benedikt and
         {Gonz{\'a}lez-L{\'o}pez}, Jorge and {Hernquist}, Lars and
         {Ivison}, Rob and {Le F{\`e}vre}, Olivier and {Marinacci}, Federico and
         {Rix}, Hans-Walter and {Swinbank}, Mark and {Vogelsberger}, Mark and
         {van der Werf}, Paul and {Wagg}, Jeff and {Yung}, L.~Y. Aaron},
        title = "{The ALMA Spectroscopic Survey in the HUDF: the Molecular Gas Content of Galaxies and Tensions with IllustrisTNG and the Santa Cruz SAM}",
      journal = {\apj},
         year = 2019,
        month = sep,
       volume = {882},
       number = {2},
          eid = {137},
        pages = {137},
          doi = {10.3847/1538-4357/ab30f2},
archivePrefix = {arXiv},
       eprint = {1903.09158},
 primaryClass = {astro-ph.GA},
       adsurl = {https://ui.adsabs.harvard.edu/abs/2019ApJ...882..137P}
}

@ARTICLE{2014MNRAS.437.1662K,
       author = {{Krumholz}, Mark R.},
        title = "{DESPOTIC - a new software library to Derive the Energetics and SPectra of Optically Thick Interstellar Clouds}",
      journal = {\mnras},
         year = "2014",
        month = "Jan",
       volume = {437},
       number = {2},
        pages = {1662-1680},
          doi = {10.1093/mnras/stt2000},
archivePrefix = {arXiv},
       eprint = {1304.2404},
 primaryClass = {astro-ph.IM},
       adsurl = {https://ui.adsabs.harvard.edu/abs/2014MNRAS.437.1662K}
}

@ARTICLE{Somerville2015a,
       author = {{Somerville}, Rachel S. and {Dav{\'e}}, Romeel},
        title = "{Physical Models of Galaxy Formation in a Cosmological Framework}",
      journal = {\araa},
         year = 2015,
        month = aug,
       volume = {53},
        pages = {51-113},
          doi = {10.1146/annurev-astro-082812-140951},
archivePrefix = {arXiv},
       eprint = {1412.2712},
 primaryClass = {astro-ph.GA},
       adsurl = {https://scixplorer.org/abs/2015ARA&A..53...51S}
}

@ARTICLE{Ferland2017,
       author = {{Ferland}, G.~J. and {Chatzikos}, M. and {Guzm{\'a}n}, F. and {Lykins}, M.~L. and {van Hoof}, P.~A.~M. and {Williams}, R.~J.~R. and {Abel}, N.~P. and {Badnell}, N.~R. and {Keenan}, F.~P. and {Porter}, R.~L. and et al.},
        title = "{The 2017 Release Cloudy}",
      journal = {\rmxaa},
         year = 2017,
        month = oct,
       volume = {53},
        pages = {385-438},
          doi = {10.48550/arXiv.1705.10877},
archivePrefix = {arXiv},
       eprint = {1705.10877},
 primaryClass = {astro-ph.GA},
       adsurl = {https://scixplorer.org/abs/2017RMxAA..53..385F}
}

@BOOK{Rasumssen2006,
       author = {{Rasmussen}, Carl Edward and {Williams}, Christopher K.~I.},
        title = "{Gaussian Processes for Machine Learning}",
         year = 2006,
       adsurl = {https://scixplorer.org/abs/2006gpml.book.....R}
}

@ARTICLE{Vogelsberger2014,
       author = {{Vogelsberger}, Mark and {Genel}, Shy and {Springel}, Volker and {Torrey}, Paul and {Sijacki}, Debora and {Xu}, Dandan and {Snyder}, Greg and {Nelson}, Dylan and {Hernquist}, Lars},
        title = "{Introducing the Illustris Project: simulating the coevolution of dark and visible matter in the Universe}",
      journal = {\mnras},
         year = 2014,
        month = oct,
       volume = {444},
       number = {2},
        pages = {1518-1547},
          doi = {10.1093/mnras/stu1536},
archivePrefix = {arXiv},
       eprint = {1405.2921},
 primaryClass = {astro-ph.CO},
       adsurl = {https://scixplorer.org/abs/2014MNRAS.444.1518V}
}

@ARTICLE{Schaye2015,
       author = {{Schaye}, Joop and {Crain}, Robert A. and {Bower}, Richard G. and {Furlong}, Michelle and {Schaller}, Matthieu and {Theuns}, Tom and {Dalla Vecchia}, Claudio and {Frenk}, Carlos S. and {McCarthy}, I.~G. and {Helly}, John C. and et al.},
        title = "{The EAGLE project: simulating the evolution and assembly of galaxies and their environments}",
      journal = {\mnras},
         year = 2015,
        month = jan,
       volume = {446},
       number = {1},
        pages = {521-554},
          doi = {10.1093/mnras/stu2058},
archivePrefix = {arXiv},
       eprint = {1407.7040},
 primaryClass = {astro-ph.GA},
       adsurl = {https://scixplorer.org/abs/2015MNRAS.446..521S}
}

@ARTICLE{Pillepich2018,
       author = {{Pillepich}, Annalisa and {Nelson}, Dylan and {Hernquist}, Lars and {Springel}, Volker and {Pakmor}, R{\"u}diger and {Torrey}, Paul and {Weinberger}, Rainer and {Genel}, Shy and {Naiman}, Jill P. and {Marinacci}, Federico and et al.},
        title = "{First results from the IllustrisTNG simulations: the stellar mass content of groups and clusters of galaxies}",
      journal = {\mnras},
         year = 2018,
        month = mar,
       volume = {475},
       number = {1},
        pages = {648-675},
          doi = {10.1093/mnras/stx3112},
archivePrefix = {arXiv},
       eprint = {1707.03406},
 primaryClass = {astro-ph.GA},
       adsurl = {https://scixplorer.org/abs/2018MNRAS.475..648P}
}

@ARTICLE{Dave2019,
       author = {{Dav{\'e}}, Romeel and {Angl{\'e}s-Alc{\'a}zar}, Daniel and {Narayanan}, Desika and {Li}, Qi and {Rafieferantsoa}, Mika H. and {Appleby}, Sarah},
        title = "{SIMBA: Cosmological simulations with black hole growth and feedback}",
      journal = {\mnras},
         year = 2019,
        month = jun,
       volume = {486},
       number = {2},
        pages = {2827-2849},
          doi = {10.1093/mnras/stz937},
archivePrefix = {arXiv},
       eprint = {1901.10203},
 primaryClass = {astro-ph.GA},
       adsurl = {https://scixplorer.org/abs/2019MNRAS.486.2827D}
}

@ARTICLE{Hopkins2018,
       author = {{Hopkins}, Philip F. and {Wetzel}, Andrew and {Kere{\v{s}}}, Du{\v{s}}an and {Faucher-Gigu{\`e}re}, Claude-Andr{\'e} and {Quataert}, Eliot and {Boylan-Kolchin}, Michael and {Murray}, Norman and {Hayward}, Christopher C. and {Garrison-Kimmel}, Shea and {Hummels}, Cameron and et al.},
        title = "{FIRE-2 simulations: physics versus numerics in galaxy formation}",
      journal = {\mnras},
         year = 2018,
        month = oct,
       volume = {480},
       number = {1},
        pages = {800-863},
          doi = {10.1093/mnras/sty1690},
archivePrefix = {arXiv},
       eprint = {1702.06148},
 primaryClass = {astro-ph.GA},
       adsurl = {https://scixplorer.org/abs/2018MNRAS.480..800H}
}

@ARTICLE{Li2016,
       author = {{Li}, Tony Y. and {Wechsler}, Risa H. and {Devaraj}, Kiruthika and {Church}, Sarah E.},
        title = "{Connecting CO Intensity Mapping to Molecular Gas and Star Formation in the Epoch of Galaxy Assembly}",
      journal = {\apj},
         year = 2016,
        month = feb,
       volume = {817},
       number = {2},
          eid = {169},
        pages = {169},
          doi = {10.3847/0004-637X/817/2/169},
archivePrefix = {arXiv},
       eprint = {1503.08833},
 primaryClass = {astro-ph.CO},
       adsurl = {https://scixplorer.org/abs/2016ApJ...817..169L}
}

@ARTICLE{Padmanabhan2019,
       author = {{Padmanabhan}, Hamsa},
        title = "{Constraining the evolution of [C II] intensity through the end stages of reionization}",
      journal = {\mnras},
         year = 2019,
        month = sep,
       volume = {488},
       number = {3},
        pages = {3014-3023},
          doi = {10.1093/mnras/stz1878},
archivePrefix = {arXiv},
       eprint = {1811.01968},
 primaryClass = {astro-ph.CO},
       adsurl = {https://scixplorer.org/abs/2019MNRAS.488.3014P}
}

@ARTICLE{Chang2027,
       author = {{Chang}, Tzu-Ching and {Lidz}, Adam},
        title = "{Line-intensity mapping}",
      journal = {\physrep},
         year = 2027,
        month = mar,
       volume = {1212},
        pages = {1-132},
          doi = {10.1016/j.physrep.2026.09.003},
archivePrefix = {arXiv},
       eprint = {2602.03011},
 primaryClass = {astro-ph.CO},
       adsurl = {https://scixplorer.org/abs/2027PhR..1212....1C}
}

@ARTICLE{Kovetz2017,
       author = {{Kovetz}, Ely D. and {Viero}, Marco P. and {Lidz}, Adam and {Newburgh}, Laura and {Rahman}, Mubdi and {Switzer}, Eric and {Kamionkowski}, Marc and {Aguirre}, James and {Alvarez}, Marcelo and {Bock}, James and et al.},
        title = "{Line-Intensity Mapping: 2017 Status Report}",
      journal = {arXiv e-prints},
         year = 2017,
        month = sep,
          eid = {arXiv:1709.09066},
        pages = {arXiv:1709.09066},
          doi = {10.48550/arXiv.1709.09066},
archivePrefix = {arXiv},
       eprint = {1709.09066},
 primaryClass = {astro-ph.CO},
       adsurl = {https://scixplorer.org/abs/2017arXiv170909066K}
}

@INPROCEEDINGS{Murphy2018,
       author = {{Murphy}, E.~J. and {Bolatto}, A. and {Chatterjee}, S. and {Casey}, C.~M. and {Chomiuk}, L. and {Dale}, D. and {de Pater}, I. and {Dickinson}, M. and {Francesco}, J.~D. and {Hallinan}, G. and et al.},
        title = "{The ngVLA Science Case and Associated Science Requirements}",
    booktitle = {Science with a Next Generation Very Large Array},
         year = 2018,
       editor = {{Murphy}, Eric},
       series = {Astronomical Society of the Pacific Conference Series},
       volume = {517},
        month = dec,
    publisher = {ASP},
        pages = {3},
          doi = {10.48550/arXiv.1810.07524},
archivePrefix = {arXiv},
       eprint = {1810.07524},
 primaryClass = {astro-ph.IM},
       adsurl = {https://scixplorer.org/abs/2018ASPC..517....3M}
}

@ARTICLE{Mroczkowski2025,
       author = {{Mroczkowski}, Tony and {Gallardo}, Patricio A. and {Timpe}, Martin and {Kiselev}, Aleksej and {Groh}, Manuel and {Kaercher}, Hans and {Reichert}, Matthias and {Cicone}, Claudia and {Puddu}, Roberto and {Dubois-dit-Bonclaude}, Pierre and et al.},
        title = "{The conceptual design of the 50-meter Atacama Large Aperture Submillimeter Telescope (AtLAST)}",
      journal = {\aap},
         year = 2025,
        month = feb,
       volume = {694},
          eid = {A142},
        pages = {A142},
          doi = {10.1051/0004-6361/202449786},
archivePrefix = {arXiv},
       eprint = {2402.18645},
 primaryClass = {astro-ph.IM},
       adsurl = {https://scixplorer.org/abs/2025A&A...694A.142M}
}

@ARTICLE{CCAT2023,
       author = {{CCAT-Prime Collaboration} and {Aravena}, Manuel and {Austermann}, Jason E. and {Basu}, Kaustuv and {Battaglia}, Nicholas and {Beringue}, Benjamin and {Bertoldi}, Frank and {Bigiel}, Frank and {Bond}, J. Richard and {Breysse}, Patrick C. and et al.},
        title = "{CCAT-prime Collaboration: Science Goals and Forecasts with Prime-Cam on the Fred Young Submillimeter Telescope}",
      journal = {\apjs},
         year = 2023,
        month = jan,
       volume = {264},
       number = {1},
          eid = {7},
        pages = {7},
          doi = {10.3847/1538-4365/ac9838},
archivePrefix = {arXiv},
       eprint = {2107.10364},
 primaryClass = {astro-ph.CO},
       adsurl = {https://scixplorer.org/abs/2023ApJS..264....7C}
}

@ARTICLE{Ade2020,
       author = {{CONCERTO Collaboration} and {Ade}, P. and {Aravena}, M. and {Barria}, E. and {Beelen}, A. and {Benoit}, A. and {B{\'e}thermin}, M. and {Bounmy}, J. and {Bourrion}, O. and {Bres}, G. and et al.},
        title = "{A wide field-of-view low-resolution spectrometer at APEX: Instrument design and scientific forecast}",
      journal = {\aap},
         year = 2020,
        month = oct,
       volume = {642},
          eid = {A60},
        pages = {A60},
          doi = {10.1051/0004-6361/202038456},
archivePrefix = {arXiv},
       eprint = {2007.14246},
 primaryClass = {astro-ph.IM},
       adsurl = {https://scixplorer.org/abs/2020A&A...642A..60C}
}

@ARTICLE{Pullen2023,
       author = {{Pullen}, Anthony R. and {Breysse}, Patrick C. and {Oxholm}, Trevor and {Switzer}, Eric R. and {Anderson}, Christopher J. and {Barrentine}, Emily and {Bolatto}, Alberto D. and {Cataldo}, Giuseppe and {Essinger-Hileman}, Thomas and {Maniyar}, Abhishek S. and et al.},
        title = "{Extragalactic science with the experiment for cryogenic large-aperture intensity mapping}",
      journal = {\mnras},
         year = 2023,
        month = jun,
       volume = {521},
       number = {4},
        pages = {6124-6142},
          doi = {10.1093/mnras/stad916},
archivePrefix = {arXiv},
       eprint = {2209.02497},
 primaryClass = {astro-ph.CO},
       adsurl = {https://scixplorer.org/abs/2023MNRAS.521.6124P}
}

@ARTICLE{Liu2020,
       author = {{Liu}, Adrian and {Shaw}, J. Richard},
        title = "{Data Analysis for Precision 21 cm Cosmology}",
      journal = {\pasp},
         year = 2020,
        month = jun,
       volume = {132},
       number = {1012},
          eid = {062001},
        pages = {062001},
          doi = {10.1088/1538-3873/ab5bfd},
archivePrefix = {arXiv},
       eprint = {1907.08211},
 primaryClass = {astro-ph.IM},
       adsurl = {https://scixplorer.org/abs/2020PASP..132f2001L}
}

@ARTICLE{Chang2010,
       author = {{Chang}, Tzu-Ching and {Pen}, Ue-Li and {Bandura}, Kevin and {Peterson}, Jeffrey B.},
        title = "{An intensity map of hydrogen 21-cm emission at redshift z\raisebox{-0.5ex}\textasciitilde0.8}",
      journal = {\nat},
         year = 2010,
        month = jul,
       volume = {466},
       number = {7305},
        pages = {463-465},
          doi = {10.1038/nature09187},
       adsurl = {https://scixplorer.org/abs/2010Natur.466..463C}
}

@ARTICLE{CHIME2026,
       author = {{Chime Collaboration} and {Amiri}, Mandana and {Bandura}, Kevin and {Chakraborty}, Arnab and {Cliche}, Jean-Fran{\c{c}}ois and {Dobbs}, Matt and {Foreman}, Simon and {Gray}, Liam and {Halpern}, Mark and {Hill}, Alex S. and et al.},
        title = "{Detection of the Cosmological 21 cm Signal in Autocorrelation at z \raisebox{-0.5ex}\textasciitilde 1 with the Canadian Hydrogen Intensity Mapping Experiment}",
      journal = {\apj},
         year = 2026,
        month = oct,
       volume = {1009},
       number = {2},
          eid = {159},
        pages = {159},
          doi = {10.3847/1538-4357/ae9835},
archivePrefix = {arXiv},
       eprint = {2511.19620},
 primaryClass = {astro-ph.CO},
       adsurl = {https://scixplorer.org/abs/2026ApJ..1009..159C}
}

@ARTICLE{Paul2026,
       author = {{Paul}, Sourabh and {Chen}, Zhaoting and {Santos}, Mario G. and {Wolz}, Laura},
        title = "{A Direct Detection of Neutral Hydrogen Intensity Mapping on Mpc Scales at z ≍ 0.32 and z ≍ 0.44}",
      journal = {\apjl},
         year = 2026,
        month = jul,
       volume = {1005},
       number = {2},
          eid = {L56},
        pages = {L56},
          doi = {10.3847/2041-8213/ae808f},
archivePrefix = {arXiv},
       eprint = {2301.11943},
 primaryClass = {astro-ph.CO},
       adsurl = {https://scixplorer.org/abs/2026ApJ..1005L..56P}
}

@ARTICLE{HERA2023,
       author = {{HERA Collaboration} and {Abdurashidova}, Zara and {Adams}, Tyrone and {Aguirre}, James E. and {Alexander}, Paul and {Ali}, Zaki S. and {Baartman}, Rushelle and {Balfour}, Yanga and {Barkana}, Rennan and {Beardsley}, Adam P. and et al.},
        title = "{Improved Constraints on the 21 cm EoR Power Spectrum and the X-Ray Heating of the IGM with HERA Phase I Observations}",
      journal = {\apj},
         year = 2023,
        month = mar,
       volume = {945},
       number = {2},
          eid = {124},
        pages = {124},
          doi = {10.3847/1538-4357/acaf50},
archivePrefix = {arXiv},
       eprint = {2210.04912},
 primaryClass = {astro-ph.CO},
       adsurl = {https://scixplorer.org/abs/2023ApJ...945..124H}
}

@ARTICLE{Karkare2022,
       author = {{Karkare}, K.~S. and {Anderson}, A.~J. and {Barry}, P.~S. and {Benson}, B.~A. and {Carlstrom}, J.~E. and {Cecil}, T. and {Chang}, C.~L. and {Dobbs}, M.~A. and {Hollister}, M. and {Keating}, G.~K. and et al.},
        title = "{SPT-SLIM: A Line Intensity Mapping Pathfinder for the South Pole Telescope}",
      journal = {Journal of Low Temperature Physics},
         year = 2022,
        month = dec,
       volume = {209},
       number = {5-6},
        pages = {758-765},
          doi = {10.1007/s10909-022-02702-2},
archivePrefix = {arXiv},
       eprint = {2111.04631},
 primaryClass = {astro-ph.IM},
       adsurl = {https://scixplorer.org/abs/2022JLTP..209..758K}
}

@ARTICLE{Chiang2026,
       author = {{Chiang}, Yi-Kuan},
        title = "{Cosmic CO and [C II] backgrounds and the fuelling of star formation over 12 Gyr}",
      journal = {Nature Astronomy},
         year = 2026,
        month = may,
       volume = {10},
        pages = {742-752},
          doi = {10.1038/s41550-026-02798-6},
archivePrefix = {arXiv},
       eprint = {2602.02658},
 primaryClass = {astro-ph.GA},
       adsurl = {https://scixplorer.org/abs/2026NatAs..10..742C}
}

@ARTICLE{Lagos2012,
       author = {{Lagos}, Claudia del P. and {Bayet}, Estelle and {Baugh}, Carlton M. and {Lacey}, Cedric G. and {Bell}, Tom A. and {Fanidakis}, Nikolaos and {Geach}, James E.},
        title = "{Predictions for the CO emission of galaxies from a coupled simulation of galaxy formation and photon-dominated regions}",
      journal = {\mnras},
         year = 2012,
        month = nov,
       volume = {426},
       number = {3},
        pages = {2142-2165},
          doi = {10.1111/j.1365-2966.2012.21905.x},
archivePrefix = {arXiv},
       eprint = {1204.0795},
 primaryClass = {astro-ph.CO},
       adsurl = {https://scixplorer.org/abs/2012MNRAS.426.2142L}
}

@ARTICLE{Popping2016,
       author = {{Popping}, Gerg{\"o} and {van Kampen}, Eelco and {Decarli}, Roberto and {Spaans}, Marco and {Somerville}, Rachel S. and {Trager}, Scott C.},
        title = "{Sub-mm emission line deep fields: CO and [C II] luminosity functions out to z = 6}",
      journal = {\mnras},
         year = 2016,
        month = sep,
       volume = {461},
       number = {1},
        pages = {93-110},
          doi = {10.1093/mnras/stw1323},
archivePrefix = {arXiv},
       eprint = {1602.02761},
 primaryClass = {astro-ph.GA},
       adsurl = {https://scixplorer.org/abs/2016MNRAS.461...93P}
}

@ARTICLE{Hirschmann2023,
       author = {{Hirschmann}, Michaela and {Charlot}, Stephane and {Feltre}, Anna and {Curtis-Lake}, Emma and {Somerville}, Rachel S. and {Chevallard}, Jacopo and {Choi}, Ena and {Nelson}, Dylan and {Morisset}, Christophe and {Plat}, Adele and et al.},
        title = "{Emission-line properties of IllustrisTNG galaxies: from local diagnostic diagrams to high-redshift predictions for JWST}",
      journal = {\mnras},
         year = 2023,
        month = dec,
       volume = {526},
       number = {3},
        pages = {3610-3636},
          doi = {10.1093/mnras/stad2955},
archivePrefix = {arXiv},
       eprint = {2212.02522},
 primaryClass = {astro-ph.GA},
       adsurl = {https://scixplorer.org/abs/2023MNRAS.526.3610H}
}

@ARTICLE{Olsen2021,
       author = {{Olsen}, Karen Pardos and {Burkhart}, Blakesley and {Mac Low}, Mordecai-Mark and {Tre{\ss}}, Robin G. and {Greve}, Thomas R. and {Vizgan}, David and {Motka}, Jay and {Borrow}, Josh and {Popping}, Gerg{\"o} and {Dav{\'e}}, Romeel and et al.},
        title = "{S{\'I}GAME v3: Gas Fragmentation in Postprocessing of Cosmological Simulations for More Accurate Infrared Line Emission Modeling}",
      journal = {\apj},
         year = 2021,
        month = nov,
       volume = {922},
       number = {1},
          eid = {88},
        pages = {88},
          doi = {10.3847/1538-4357/ac20d4},
archivePrefix = {arXiv},
       eprint = {2102.02868},
 primaryClass = {astro-ph.GA},
       adsurl = {https://scixplorer.org/abs/2021ApJ...922...88O}
}

@ARTICLE{Narayanan2014,
       author = {{Narayanan}, Desika and {Krumholz}, Mark R.},
        title = "{A theory for the excitation of CO in star-forming galaxies}",
      journal = {\mnras},
         year = 2014,
        month = aug,
       volume = {442},
       number = {2},
        pages = {1411-1428},
          doi = {10.1093/mnras/stu834},
archivePrefix = {arXiv},
       eprint = {1401.2998},
 primaryClass = {astro-ph.GA},
       adsurl = {https://scixplorer.org/abs/2014MNRAS.442.1411N}
}

@ARTICLE{Olsen2017,
       author = {{Olsen}, Karen and {Greve}, Thomas R. and {Narayanan}, Desika and {Thompson}, Robert and {Dav{\'e}}, Romeel and {Niebla Rios}, Luis and {Stawinski}, Stephanie},
        title = "{S{\'I}GAME Simulations of the [CII], [OI], and [OIII] Line Emission from Star-forming Galaxies at z≃ 6}",
      journal = {\apj},
         year = 2017,
        month = sep,
       volume = {846},
       number = {2},
          eid = {105},
        pages = {105},
          doi = {10.3847/1538-4357/aa86b4},
archivePrefix = {arXiv},
       eprint = {1708.04936},
 primaryClass = {astro-ph.GA},
       adsurl = {https://scixplorer.org/abs/2017ApJ...846..105O}
}

@ARTICLE{Garcia2024,
       author = {{Garcia}, Karolina and {Narayanan}, Desika and {Popping}, Gerg{\"o} and {Anirudh}, R. and {Sutherland}, Sagan and {Kaasinen}, Melanie},
        title = "{SLICK: Modeling a Universe of Molecular Line Luminosities in Hydrodynamical Simulations}",
      journal = {\apj},
         year = 2024,
        month = oct,
       volume = {974},
       number = {2},
          eid = {197},
        pages = {197},
          doi = {10.3847/1538-4357/ad642c},
archivePrefix = {arXiv},
       eprint = {2311.01508},
 primaryClass = {astro-ph.GA},
       adsurl = {https://scixplorer.org/abs/2024ApJ...974..197G}
}

@ARTICLE{Jespersen2022,
       author = {{Jespersen}, Christian Kragh and {Cranmer}, Miles and {Melchior}, Peter and {Ho}, Shirley and {Somerville}, Rachel S. and {Gabrielpillai}, Austen},
        title = "{Mangrove: Learning Galaxy Properties from Merger Trees}",
      journal = {\apj},
         year = 2022,
        month = dec,
       volume = {941},
       number = {1},
          eid = {7},
        pages = {7},
          doi = {10.3847/1538-4357/ac9b18},
archivePrefix = {arXiv},
       eprint = {2210.13473},
 primaryClass = {astro-ph.GA},
       adsurl = {https://scixplorer.org/abs/2022ApJ...941....7J}
}

@ARTICLE{Chuang2024,
       author = {{Chuang}, Chen-Yu and {Jespersen}, Christian Kragh and {Lin}, Yen-Ting and {Ho}, Shirley and {Genel}, Shy},
        title = "{Leaving No Branches Behind: Predicting Baryonic Properties of Galaxies from Merger Trees}",
      journal = {\apj},
         year = 2024,
        month = apr,
       volume = {965},
       number = {2},
          eid = {101},
        pages = {101},
          doi = {10.3847/1538-4357/ad2b6c},
archivePrefix = {arXiv},
       eprint = {2311.09162},
 primaryClass = {astro-ph.GA},
       adsurl = {https://scixplorer.org/abs/2024ApJ...965..101C}
}




\appendix

\section{Further TNG tests}
\label{app:TNG}
\begin{figure*}
\centering
\includegraphics[width=\textwidth]{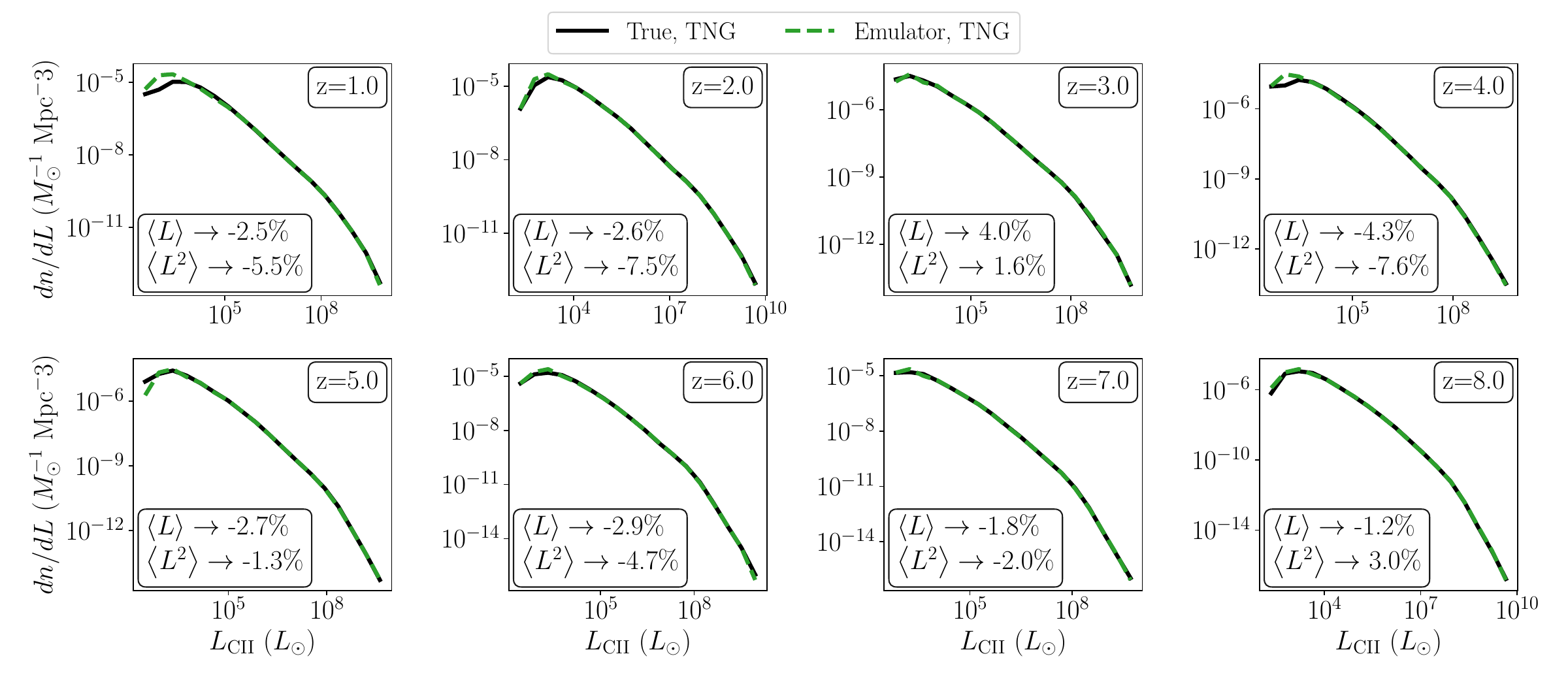}
\caption{Same as Fig. \ref{fig:dndL}, but using a TNG-like validation sample}
\label{fig:dndL_TNG_app}
\end{figure*}

\begin{figure}
\centering
\includegraphics[width=\columnwidth]{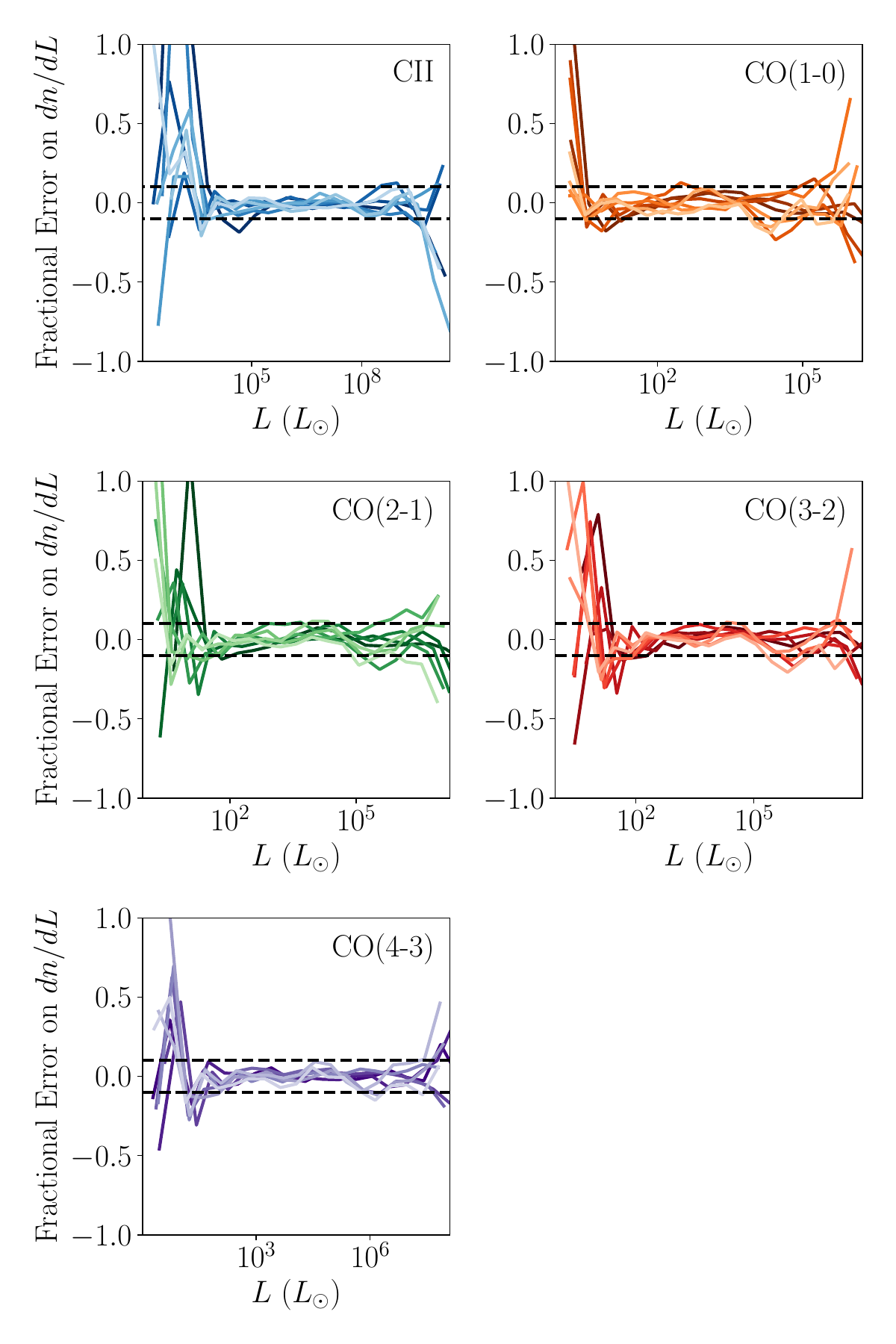}
\caption{Same as Fig. \ref{fig:dndL_res}, but using a TNG-like validation sample}
\label{fig:dndL_res_TNG}
\end{figure}

\begin{figure}
\centering
\includegraphics[width=\columnwidth]{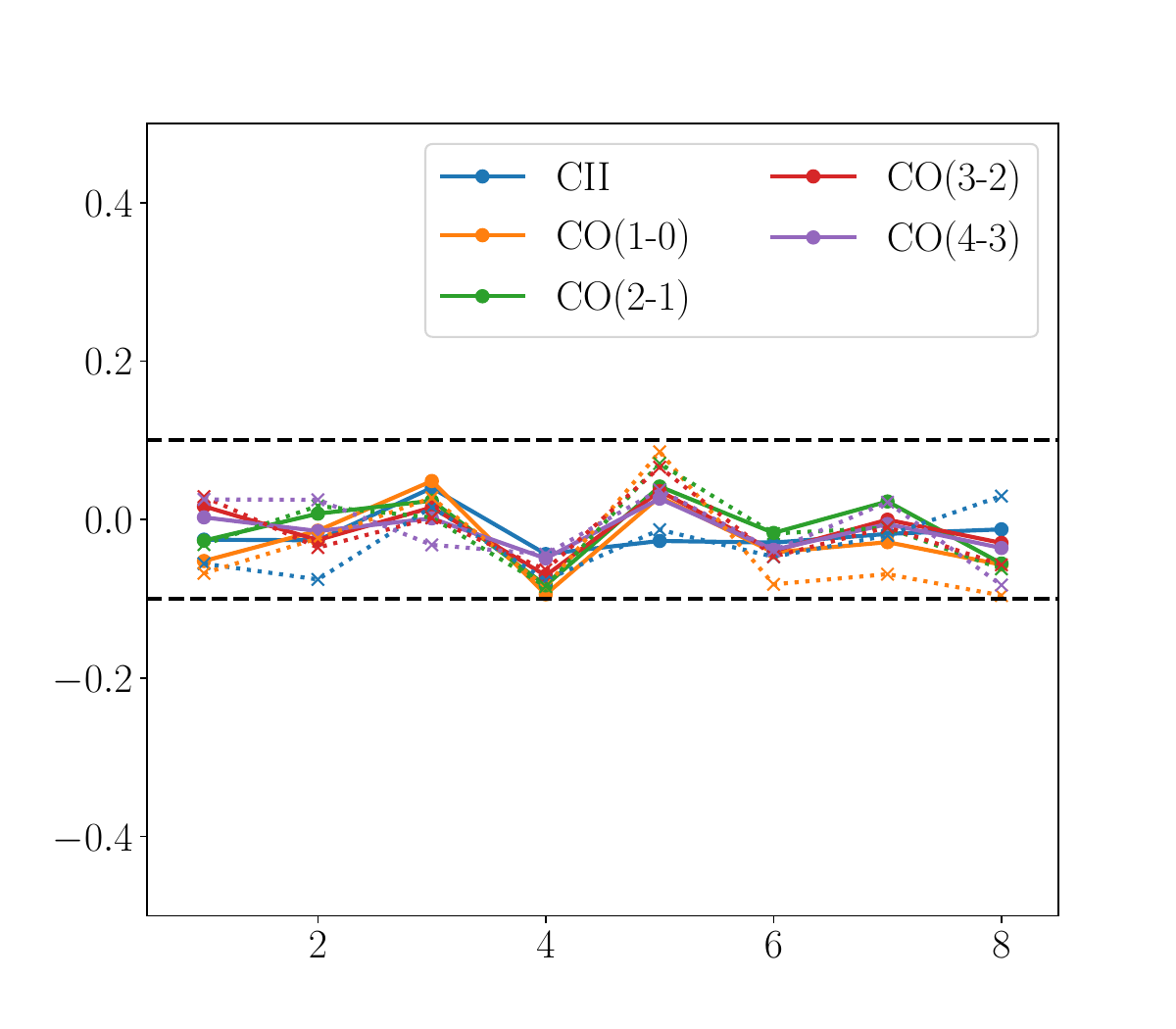}
\caption{Same as Fig. \ref{fig:acc}, but using a TNG-like validation sample}
\label{fig:acc_TNG}
\end{figure}

Here we repeat our basic accuracy tests on our TNG-like galaxy sample. Figure \ref{fig:dndL_TNG_app} repeats the computation from Fig. \ref{fig:dndL} using the TNG-like sample instead of the submm SAM sample. We see a similar level of performance, with visible deviations restricted to the lowest luminosity bins. Figure \ref{fig:dndL_res_TNG} shows the residuals between the true and emulated TNG luminosity functions, again demonstrating the same qualitative behavior as Fig. \ref{fig:dndL_res}.  Finally, Figure \ref{fig:acc_TNG} shows the fractional error on the first and second moments of the TNG line luminosity functions, again following the same format as Fig. \ref{fig:acc}.

\bsp	
\label{lastpage}
\end{document}